\def\llncs{0}
\def\fullpage{1}
\def\anonymous{0}
\def\authnote{1}
\def\notxfont{0}
\def\submission{0}

\ifnum\submission=1
\def\llncs{1}
\fi

\ifnum\llncs=1
\documentclass[envcountsect,a4paper,runningheads,10pt]{llncs}
\else
	\documentclass[letterpaper,hmargin=1.05in,vmargin=1.05in,11pt]{article}
			\ifnum\fullpage=1
		\usepackage{fullpage}
		\fi
\fi

\usepackage{CJKutf8}

\usepackage[%
  colorlinks=true,
  citecolor=blue,
  hypertexnames=false,
  pagebackref=true
]{hyperref}

\usepackage{amsmath, amsfonts, amssymb, mathtools,amscd}

\usepackage{amsthm}

\usepackage{lmodern}
\usepackage[T1]{fontenc}
\usepackage[utf8]{inputenc}

\usepackage{etex}

\usepackage{arydshln} 
\usepackage{url}
\usepackage{ifthen}
\usepackage{bm}
\usepackage{multirow}
\usepackage[dvips]{graphicx}

\usepackage[usenames]{color}
\usepackage{xcolor,colortbl} 
\usepackage{threeparttable}
\usepackage{comment}
\usepackage{paralist,verbatim}
\usepackage{cases}
\usepackage{booktabs}
\usepackage{braket}
\usepackage{cancel}
\usepackage{ascmac}
\usepackage{framed}
\usepackage{authblk}
\usepackage{pifont}
\usepackage{qcircuit}
\usepackage{tikz}
\usetikzlibrary{cd}
\usepackage[capitalise,noabbrev]{cleveref}
\usepackage[absolute]{textpos}
\usepackage[final]{microtype}
\usepackage[absolute]{textpos}
\usepackage{everypage}

\usepackage{algorithmic}
\usepackage{algorithm}
\usepackage{here}

\usepackage[normalem]{ulem}

\DeclareMathAlphabet{\mathpzc}{OT1}{pzc}{m}{it}

\definecolor{darkblue}{rgb}{0,0,0.6}
\definecolor{darkgreen}{rgb}{0,0.5,0}
\definecolor{maroon}{rgb}{0.5,0.1,0.1}
\definecolor{dpurple}{rgb}{0.2,0,0.65}

\newtheoremstyle{thicktheorem}%
{\topsep}
{\topsep}
{\itshape}{}%
{\bfseries}%
{.}
{ }%
{\thmname{#1}\thmnumber{ #2}%
		\thmnote{ (#3)}%
}

\newtheoremstyle{remark}
{\topsep}
{\topsep}
	{}
	{}
	{}
	{.}
	{ }
	{\textit{\thmname{#1}}\thmnumber{ #2}
			\thmnote{ (#3)}%
	}

\ifnum\llncs=0
	\theoremstyle{thicktheorem}
	\newtheorem{theorem}{Theorem}[section]
	\newtheorem{lemma}[theorem]{Lemma}
	\newtheorem{corollary}[theorem]{Corollary}
	\newtheorem{proposition}[theorem]{Proposition}
	\newtheorem{definition}[theorem]{Definition}

        \newtheorem{construction}[theorem]{Construction}

	\theoremstyle{remark}
	\newtheorem{claim}[theorem]{Claim}
	\newtheorem{remark}[theorem]{Remark}

	\AddToHook{env/lemma/begin}{\crefalias{theorem}{lemma}}
	\AddToHook{env/corollary/begin}{\crefalias{theorem}{corollary}}
	\AddToHook{env/proposition/begin}{\crefalias{theorem}{proposition}}
	\AddToHook{env/definition/begin}{\crefalias{theorem}{definition}}
	\AddToHook{env/game/begin}{\crefalias{theorem}{game}}
	\AddToHook{env/fact/begin}{\crefalias{theorem}{fact}}
	\AddToHook{env/construction/begin}{\crefalias{theorem}{construction}}
	\AddToHook{env/claim/begin}{\crefalias{theorem}{claim}}
	\AddToHook{env/remark/begin}{\crefalias{theorem}{remark}}
	\AddToHook{env/example/begin}{\crefalias{theorem}{example}}
	\AddToHook{env/note/begin}{\crefalias{theorem}{note}}
	\AddToHook{env/conjecture/begin}{\crefalias{theorem}{conjecture}}
	\crefname{game}{Game}{Games}
\else
\fi
	\crefname{theorem}{Theorem}{Theorems}
	\crefname{assumption}{Assumption}{Assumptions}
	\crefname{construction}{Construction}{Constructions}
	\crefname{corollary}{Corollary}{Corollaries}
	\crefname{conjecture}{Conjecture}{Conjectures}
	\crefname{definition}{Definition}{Definitions}
	\crefname{example}{Example}{Examples}
	\crefname{experiment}{Experiment}{Experiments}
	\crefname{counterexample}{Counterexample}{Counterexamples}
	\crefname{lemma}{Lemma}{Lemmata}
	\crefname{observation}{Observation}{Observations}
	\crefname{proposition}{Proposition}{Propositions}
	\crefname{remark}{Remark}{Remarks}
	\crefname{claim}{Claim}{Claims}
	\crefname{fact}{Fact}{Facts}
	\crefname{note}{Note}{Notes}

\ifnum\llncs=1
 \crefname{appendix}{App.}{Appendices}
 \crefname{section}{Sec.}{Sections}
\else
\fi

\ifnum\llncs=1
\renewcommand*{\backref}[1]{}
\else
	\renewcommand*{\backref}[1]{(Cited on page~#1.)}
	\ifnum\notxfont=1
	\else
		\usepackage{newtxtext}
	\fi
\fi

\usepackage{fancyhdr}

\ifnum\authnote=0  
\newcommand{\mor}[1]{}
\newcommand{\shogo}[1]{}
\newcommand{\takashi}[1]{}
\newcommand{\fuyuki}[1]{}
\newcommand{\minki}[1]{}

\else
\newcommand{\shogo}[1]{$\ll$\textsf{\color{darkgreen} Shogo: { #1}}$\gg$}

\DeclareRobustCommand{\Erase}{\bgroup\markoverwith{\textcolor{red}{\rlap{\rule[0.7ex]{2pt}{0.4pt}}\rule[0.3ex]{2pt}{0.4pt}}}\ULon}

\fi

\newcommand{\Support}{\mathrm{supp}}

\newcommand{\cA}{\mathcal{A}}

\newcommand{\cD}{\mathcal{D}}

\newcommand{\cO}{\mathcal{O}}
\newcommand{\cP}{\mathcal{P}}

\newcommand{\cU}{\mathcal{U}}

\def\makeuppercase#1{
\expandafter\newcommand\csname tl#1\endcsname{\widetilde{#1}}
}

\def\makelowercase#1{
\expandafter\newcommand\csname tl#1\endcsname{\widetilde{#1}}
}

\newcommand{\N}{\mathbb{N}}

\newcommand{\secp}{\lambda}

\newcommand{\view}{\mathsf{view}}

\newcommand{\Adv}{\mathsf{Adv}}

\newcommand{\hybi}[1]{\mathsf{Hyb}_{#1}}

\newcommand*{\sk}{\keys{sk}}

\newcommand*{\keys}[1]{\mathsf{#1}}

\newcommand*{\algo}[1]{\ensuremath{\mathsf{#1}}}

\newenvironment{boxfig}[2]{\begin{figure}[#1]\fbox{\begin{minipage}{0.97\linewidth}
                        \vspace{0.2em}
                        \makebox[0.025\linewidth]{}
                        \begin{minipage}{0.95\linewidth}
            {{
                        #2 }}
                        \end{minipage}
                        \vspace{0.2em}
                        \end{minipage}}}{\end{figure}}

\newcommand{\bit}{\{0,1\}}

\newcommand{\KeyGen}{\algo{KeyGen}}

\newcommand{\Enc}{\algo{Enc}}

\newcommand{\Dec}{\algo{Dec}}

\newcommand{\negl}{{\mathsf{negl}}}

\DeclareMathOperator*{\Exp}{\mathbb{E}}

\usetikzlibrary{decorations.markings}
\tikzset{
  cross/.style={
    postaction={decorate,decoration={markings,
    mark=at position 0.45 with {\draw[-,line width=1pt] (-10pt,-10pt) -- (10pt,10pt);\draw[-,line width=1pt] (-10pt,10pt) -- (10pt,-10pt);}}}
  }
}

\makeatletter
\DeclareRobustCommand
  \myvdots{\vbox{\baselineskip4\p@ \lineskiplimit\z@
    \hbox{.}\hbox{.}\hbox{.}}}
\makeatother

\theoremstyle{definition}


\title{Secret-Key Pseudorandom Codes Outside Cryptomania}

\ifnum\anonymous=1
\ifnum\llncs=1
\author{\empty}\institute{\empty}
\else
\author{}
\fi
\else
\ifnum\llncs=1
\author{Shogo Yamada}
\institute{Yukawa Institute for Theoretical Physics, Kyoto University, Kyoto, Japan}
\else
\author[1]{Shogo Yamada
\thanks{Email: \texttt{shogo.yamada@yukawa.kyoto-u.ac.jp}}}
\affil[1]{Yukawa Institute for Theoretical Physics, Kyoto University, Kyoto, Japan}

\fi 
\fi

\date{\today}

\begin{document}
\begin{CJK}{UTF8}{ipxm}

\maketitle
\begin{abstract}
Undetectable and robust watermarking for generative models is characterized by secret-key pseudorandom codes (PRCs).
A secret-key PRC is a secret-key encryption scheme whose ciphertexts are pseudorandom and can be decrypted even after a constant fraction of their bits are flipped.
Secret-key PRCs are known to be a strong assumption in the sense that they cannot be constructed in a black-box way from most cryptographic primitives, including public-key encryption (PKE) and key agreement [Garg, Gunn, and Wang, TCC 2025; D{\"o}ttling, M{\"u}ller, and Rajasree, TCC 2025].
In contrast, it has been open whether secret-key PRCs imply key agreement or PKE.
In the terminology of Impagliazzo, the question is whether secret-key PRCs exist only in Cryptomania, the world where two parties can agree on a secret over a public channel.

We answer this question in the negative for black-box constructions.
We construct an oracle relative to which ideal robust secret-key PRCs exist but key agreement does not, where ideal robustness is the strongest security notion for secret-key PRCs.
Hence secret-key PRCs could exist outside Cryptomania.
Together with the known impossibility above, our result shows that secret-key PRCs and PKE are incomparable with respect to black-box constructions.
Consequently, undetectable and robust watermarking is also incomparable with PKE in this sense.
\end{abstract}

\clearpage
\setcounter{tocdepth}{2}
\tableofcontents
\newpage
\section{Introduction}
\label{sec:introduction}

Watermarking for generative models makes it possible to tell whether content was output by a model, and it has become an important cryptographic tool with the widespread use of generative AI.
Among such schemes, undetectable and robust watermarking is especially important \cite{EPRINT:ChrGunZam23,C:ChrGun24}.
Undetectability ensures that without the secret key, watermarked outputs are computationally indistinguishable from the original outputs, so the watermark does not degrade the quality of the outputs.
Robustness ensures that the watermark can be detected with the secret key even after a small part of the output is modified.
This property matters because a user may edit the output, for example to remove the watermark.
It is therefore natural to study which cryptographic assumption is necessary and sufficient for undetectable and robust watermarking, and how strong this assumption is.

Undetectable and robust watermarking is characterized by secret-key pseudorandom codes (PRCs) \cite{C:ChrGun24}.
A secret-key PRC is a secret-key encryption scheme whose ciphertexts, called codewords, are computationally indistinguishable from uniformly random strings.
These codewords can be decrypted even after a constant fraction of their bits are flipped.
Secret-key PRCs are sufficient, since undetectable and robust watermarking can be constructed from them \cite{C:ChrGun24}.
They are also known to be necessary \cite{STOC:AACDG25,EPRINT:Christ26}.
The question is thus how strong an assumption secret-key PRCs are.

Secret-key PRCs are known to be a strong assumption in the sense that they cannot be constructed in a black-box way from most cryptographic primitives \cite{TCC:GarGunWan25,TCC:DotMulRaj25}.
In particular, secret-key PRCs that are robust to constant-fraction bit flip noise have no black-box construction from one-way functions, public-key encryption (PKE), or even virtual black-box obfuscation \cite{TCC:GarGunWan25}.

In contrast, it has been open whether secret-key PRCs are strong enough to imply public-key cryptography.
No construction of PKE or key agreement from secret-key PRCs is known, and proving that no such black-box construction exists was posed as an open problem in \cite{EPRINT:Christ26}.
In the terminology of Impagliazzo \cite{SCT:Impagliazzo95}, the question is whether secret-key PRCs exist only in Cryptomania, the world where two parties can agree on a secret over a public channel.
\begin{center}
\emph{Do secret-key PRCs imply key agreement or public-key encryption?}
\end{center}

\subsection{This work}
We answer this question in the negative for black-box constructions.
\begin{theorem}[Informal]
\label{thm:informal-separation}
For every constant $\delta<1/4$ and $\varepsilon>0$, there is an oracle relative to which an ideal $\delta$-robust secret-key PRC with rate at least $1-h_2(\delta)-\varepsilon$ exists, but no key-agreement protocol with polynomially many rounds exists.
Here $h_2$ denotes the binary entropy function.
\end{theorem}
Here, ideal $\delta$-robustness \cite{STOC:AACDG25} is the strongest security notion for secret-key PRCs.
It requires that no efficient adversary querying both the encoder and the decoder can distinguish the PRC from an ideal random code and its decoder.
In this code, codewords are uniformly random strings, and the decoder maps any string within relative Hamming distance $\delta$ of a codeword to the message of that codeword and rejects all other strings.
The range $\delta<1/4$ is the best possible for multi-bit messages \cite{STOC:AACDG25}.\footnote{This holds if the decoder is deterministic, as in our definition of PRCs.}

Together with the impossibility of constructing secret-key PRCs from PKE \cite{TCC:GarGunWan25}, our result shows that secret-key PRCs and PKE are incomparable with respect to black-box constructions.
Since PKE implies two-message key agreement, our oracle rules out fully black-box constructions \cite{TCC:ReiTreVad04} of both key agreement and PKE from secret-key PRCs.

Since undetectable and robust watermarking is characterized by secret-key PRCs, it is also incomparable with most public-key cryptography.
Moreover, watermarking that is robust even against attackers querying both the watermarked model and the detector can be constructed from PRCs with ideal robustness \cite{C:ChrGun24,STOC:AACDG25}.
\Cref{thm:informal-separation} therefore rules out fully black-box constructions of key agreement even from such watermarking.

\subsection{Future direction}
Generative AI has motivated new cryptographic primitives whose relation to conventional ones is not well understood.
PRCs come from watermarking for generative models~\cite{C:ChrGun24}.
Another example is pseudorandom noise-resilient key exchange \cite{PNR26}, introduced to study whether AI agents can hold a hidden conversation under auditing.
In such a key exchange, the transcript is pseudorandom, and the parties agree on a key even if each bit of the transcript is flipped independently with a constant probability.
Both primitives require pseudorandomness and resilience to noise at the same time.

With respect to black-box constructions, secret-key PRCs belong neither to the primitives of Minicrypt, which can be constructed from one-way functions, nor to those of Cryptomania, which imply key agreement.
Indeed, they have no black-box construction from one-way functions or even PKE \cite{TCC:GarGunWan25}, and by our result they do not imply key agreement in a black-box way.
In contrast, pseudorandom noise-resilient key exchange implies key agreement by definition, but to our knowledge, it is open whether it has a black-box construction from PKE or key agreement.

It would be interesting to know where other primitives motivated by AI belong.
Do such primitives typically have no black-box construction from PKE?
Is there a simple assumption from which they can be constructed, just as the primitives of Minicrypt can be constructed from one-way functions?

\subsection{Related work}

\paragraph{Black-box separations for PRCs.}
Two works show separations in the opposite direction \cite{TCC:GarGunWan25,TCC:DotMulRaj25}.
They prove that PRCs robust to a constant rate of random errors cannot be constructed in a black-box way from other primitives.
The first work \cite{TCC:GarGunWan25} rules out constructions from any primitive that can be built from random oracles, generic multilinear groups, or virtual black-box obfuscation.
The second work \cite{TCC:DotMulRaj25} rules out constructions from a class of oracles called local oracles, which includes random oracles and trapdoor permutation oracles.
A follow-up work \cite{EPRINT:DotMulRaj26} rules out constructions in the quantum random oracle model, where the algorithms of the PRC may be quantum but its keys and codewords are classical.

\paragraph{Concurrent work.}
A concurrent work \cite{ARXIV:WanWan26} also shows that there is no fully black-box construction of key agreement from ideal secret-key PRCs.
Its oracle and proof are essentially the same as ours.
Both oracles consist of a random function, a decoder that, given a string, finds an input on which the random function outputs a nearby string, and a PSPACE oracle.
In both proofs, the eavesdropper learns not only the heavy queries to the random function but also those to the decoder, as we explain in \cref{sec:overview}.

\subsection{AI usage statement}
The author developed the main ideas of this work, including the oracle, the construction of PRCs, and the attack on key agreement.
ChatGPT Astra was used to work out the technical proofs, and Claude and Gemini were used to draft and edit the manuscript.
The author revised the final manuscript and checked the proofs.
The author takes full responsibility for the correctness of this work.

\section{Technical overview}
\label{sec:overview}

In this section, we give a high-level idea of our construction of an oracle $\cO$ relative to which pseudorandom error-correcting codes (PRCs) exist but key agreement does not.
The oracle $\cO$ consists of a random function $R$, its decoder $\mathrm{Inv}$, which is parameterized by a constant $\delta\in(0,1/4)$, and a membership oracle $L$ for a PSPACE-complete language.
For each $n$ and each $k\in\bit^n$, $R(k,\cdot)$ is an independent uniformly random function from $\bit^n$ to $\bit^{10n}$.
For $k \in \bit^n$ and $y \in \bit^{10n}$, if exactly one $x \in \bit^n$ has $R(k,x)$ within Hamming distance $10\delta n$ of $y$, then $\mathrm{Inv}(k,y)$ returns that $x$.
Otherwise, $\mathrm{Inv}(k,y)$ returns $\bot$.

\subsection{Pseudorandom codes}
\label{subsec:overview-prc}

First, we recall that a PRC consists of three algorithms $(\KeyGen,\Enc,\Dec)$.
The key generation algorithm $\KeyGen(1^\secp)$ outputs a secret key $\sk$.
The encryption algorithm $\Enc(\sk,x)$ outputs a ciphertext for a message $x$, and the decoding algorithm $\Dec(\sk,y)$ outputs a message or $\bot$ for a string $y$.
Pseudorandomness requires that no efficient adversary can distinguish oracle access to $\Enc(\sk,\cdot)$ from an oracle that returns a fresh uniformly random string on each query.
Soundness requires that $\Dec(\sk,\cdot)$ output $\bot$ on any string fixed independently of $\sk$ with overwhelming probability.

\Cref{thm:informal-separation} asks for PRCs with ideal robustness and high rate, but by known transformations we only need to construct PRCs with weaker robustness and low rate.
First, the transformation of \cite{STOC:AACDG25} turns adaptive $\delta$-robustness into ideal $\delta$-robustness with almost no loss in rate, where adaptive $\delta$-robustness means that no efficient adversary with oracle access to $\Enc(\sk,\cdot)$ can output a string that lies within relative Hamming distance $\delta$ of a ciphertext returned by the oracle but on which $\Dec(\sk,\cdot)$ does not output the corresponding message.
Second, for any constant $\delta' < \delta$, the transformation of \cite{LSW26} obtains an adaptively $\delta'$-robust PRC with rate close to $1 - h_2(\delta')$ from a single-bit adaptively $\delta$-robust PRC.
Therefore, it suffices to construct a single-bit adaptively $\delta$-robust PRC.

\paragraph{Construction.}
We construct a single-bit PRC from $R$ and $\mathrm{Inv}$ as follows.
For security parameter $\secp$, we use $R$ and $\mathrm{Inv}$ at input length $n = \secp$, and $\KeyGen(1^\secp)$ outputs a uniformly random $k \in \bit^\secp$.
To encrypt a bit $b$, $\Enc(k,b)$ samples a uniformly random $r \in \bit^{\secp-1}$ and outputs $R(k, b \Vert r)$.
To decode a string $y$, $\Dec(k,y)$ outputs $\bot$ if $\mathrm{Inv}(k,y) = \bot$, and otherwise outputs the first bit of $\mathrm{Inv}(k,y)$.

First, we show that the above construction satisfies pseudorandomness.
The proof is the same as the proof that pseudorandom functions (PRFs) exist in the random oracle model.
Let $T$ be a uniformly random function independent of $\cO$, and let $\mathrm{Inv}_T$ be its decoder.
Unless the adversary guesses $k$, it does not notice when $R(k,\cdot)$ and $\mathrm{Inv}(k,\cdot)$ are replaced with $T$ and $\mathrm{Inv}_T$ in $\Enc(k,\cdot)$ and $\Dec(k,\cdot)$.
After the replacement, the ciphertexts $T(b \Vert r)$ are independent and uniformly random as long as the inputs $b \Vert r$ do not repeat.
Since such a repetition occurs with negligible probability, this shows pseudorandomness.

Soundness holds because the codewords of each key are sparse, where a codeword for the key $k$ is a string $R(k,x)$ for some $x\in\bit^\secp$.
Each key has only $2^\secp$ codewords among the $2^{10\secp}$ strings of length $10\secp$.
Since $\delta<1/4$, only an exponentially small fraction of all strings lie within distance $10\delta\secp$ of one of them.
Therefore, a string fixed independently of the key is unlikely to be close to a codeword for that key, so the decoder outputs $\bot$ on it.

Finally, we show adaptive robustness.
Our goal is to show that no efficient adversary with oracle access to $\Enc(k,\cdot)$ can output a string $y$ that lies within relative Hamming distance $\delta$ of a returned ciphertext but on which $\Dec(k,\cdot)$ does not output the corresponding message.
As in the proof of pseudorandomness, we can replace $R(k,\cdot)$ and $\mathrm{Inv}(k,\cdot)$ with $T$ and $\mathrm{Inv}_T$.
Then the oracle answers each query $b$ with $T(x)$, where $x = b \Vert r$ for a fresh uniformly random $r$.
Since ciphertexts have length $10\secp$, it suffices to bound the probability that $y$ is close to some returned ciphertext $T(x)$, that is, within distance $10\delta\secp$ of it, but the decoder does not output the first bit of $x$ on input $y$.

If the decoder using $\mathrm{Inv}_T$ does not output the first bit of $x$ on input $y$, then $y$ must also be close to the codeword $T(x')$ of another input $x'\ne x$, because $\mathrm{Inv}_T$ returns the unique input whose codeword is close to $y$.
This is unlikely because $T$ is a uniformly random function independent of $\cO$.
First, suppose that $T(x')$ is also a returned ciphertext.
Since both $T(x)$ and $T(x')$ are close to $y$, they differ from each other in at most a $2\delta<1/2$ fraction of the positions.
However, since $T$ is a random function, $T(x)$ and $T(x')$ are independent and uniformly random, so they differ in about half of the positions except with negligible probability.
Next, suppose that $T(x')$ is not a returned ciphertext.
Since $T$ is independent of $\cO$, the adversary learns about $T$ only from the returned ciphertexts, so $T(x')$ is uniformly random and independent of $y$.
As in the proof of soundness, such codewords are so sparse that one of them is close to $y$ only with negligible probability.
Consequently, the decoder outputs the first bit of $x$ except with negligible probability, which shows adaptive robustness.

\subsection{Ruling out key agreement}
\label{subsec:overview-ka}

\paragraph{The attack against a random oracle.}
For any key agreement between Alice and Bob, we construct an eavesdropper Eve who guesses Bob's key with almost the same probability as Alice.
When the oracle consists only of $R$, namely in the random oracle model, key agreement is known not to exist~\cite{STOC:ImpRud89,JC:BarMah17}.
Thus, we first recall how to break it in the random oracle model.

If Alice's and Bob's views are independent conditioned on Eve's view, then Eve can sample Alice's view conditioned on her own view and output the key computed from it.
Here, a party's view consists of that party's internal randomness, the transcript, and that party's oracle queries and answers.
Under conditional independence, the sampled view together with Bob's view is distributed as Alice's real view together with Bob's view.
Therefore, Eve's key matches Bob's key with the same probability as Alice's key.

In the random oracle model, the views are correlated only through inputs that both Alice and Bob have queried but Eve has not.
Because the answers of $R$ on distinct inputs are independent, inputs queried by only one party or already queried by Eve create no correlation.
For example, Alice and Bob can query $R$ on a common input unknown to Eve and use the answer as the key, leaving the views correlated.

Eve therefore queries $R$ on every input that Alice or Bob is likely to have queried, and she does so after every query of Alice or Bob.
This keeps the views almost independent throughout the protocol.
If they are almost independent before the next query of one party, then that query rarely hits an input of the other party that Eve did not consider likely, so the views remain almost independent.

\begin{figure}[t]
\centering
\begin{tikzpicture}[x=1cm,y=1cm,lbl/.style={font=\footnotesize}]
\draw[gray!70] (0,0) circle (1.1);
\fill (0,0) circle (1.2pt) node[below left,lbl] {$y$};
\fill[blue!75!black] (0.5,0.45) circle (2.2pt);
\node[lbl,anchor=west] at (0.95,0.95) {$R(k,x)$};
\foreach \p in {(-2,1.2),(1.9,-1.1),(-1.8,-1),(2.4,-0.2)} {\draw \p circle (2pt);}
\node[lbl] at (0,-1.4) {$B(y)$};
\end{tikzpicture}
\caption{Bob uses $\mathrm{Inv}$ to find the input $x$ queried by Alice.
The circle is the ball $B(y)$ of strings within distance $10\delta n$ of $y$.
The blue dot is the codeword that Alice obtained, and open dots are the other codewords for $k$.
Since $R(k,x)$ is the only codeword in $B(y)$, Bob's query $\mathrm{Inv}(k,y)$ returns $x$.}
\label{fig:overview-decoder}
\end{figure}
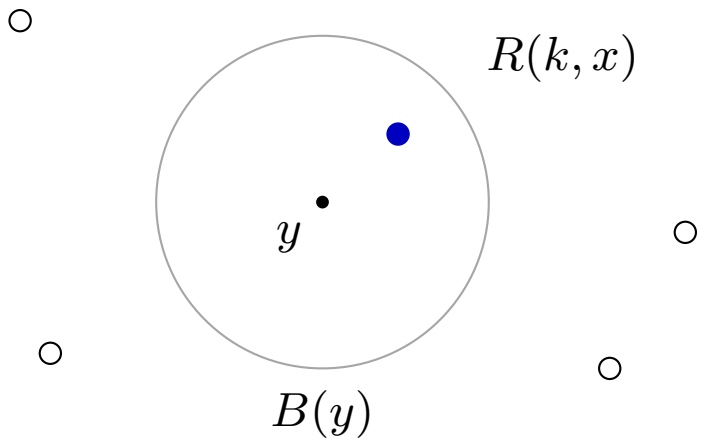

\paragraph{Construction of Eve.}
With $\mathrm{Inv}$, however, querying $R$ on likely inputs is not enough, because a party can use $\mathrm{Inv}$ to find an input that the other party has queried but that Eve cannot guess.
For example, consider the situation in \cref{fig:overview-decoder}, where Alice picks uniform $k$ and $x$, flips a few bits of $R(k,x)$ to obtain $y$, and sends $k$ and $y$ to Bob.
Bob obtains $x$ from $\mathrm{Inv}(k,y)$, so Alice and Bob can use the first bit of $x$ as the key even though they have no common query to $R$.
Moreover, $x$ looks uniform to Eve if she queries only $R$, so she finds no input that is likely to have been queried.

To find such inputs, Eve keeps making queries to $R$ and $\mathrm{Inv}$ that are likely to give her a codeword that Alice or Bob knows but she does not.
In the example of \cref{fig:overview-decoder}, a single query to $\mathrm{Inv}$ on $(k,y)$ finds $x$, so Eve does not need to guess it.

\begin{figure}[t]
\centering
\begin{tikzpicture}[x=1cm,y=1cm,
  nfstep/.style={draw,rounded corners=2pt,fill=white,minimum width=2.1cm,minimum height=0.9cm,align=center,font=\footnotesize},
  lbl/.style={font=\footnotesize}]
\draw[gray!60] (-1.2,2.4) -- (13.55,2.4);
\draw[gray!60] (-1.2,0) -- (13.55,0);
\node[anchor=east] at (-1.3,2.4) {Alice};
\node[anchor=east] at (-1.3,0) {Bob};
\foreach \i in {1,...,6} {\node[lbl,gray] at ({2.5*(\i-1)},3.2) {step \i};}
\draw (-1.05,3.55) -- (-1.05,3.7) -- (6.05,3.7) -- (6.05,3.55);
\node[lbl] at (2.5,3.95) {round 1: Alice sends $m_1$};
\draw (6.45,3.55) -- (6.45,3.7) -- (13.55,3.7) -- (13.55,3.55);
\node[lbl] at (10,3.95) {round 2: Bob sends $m_2$};
\node[nfstep] at (0,2.4) {$R(k,x)$};
\node[nfstep] at (2.5,2.4) {$\mathrm{Inv}(k,y)=x$\\then $R(k,x)$};
\node[nfstep] at (5,2.4) {no query to\\$R$ or $\mathrm{Inv}$};
\node[nfstep] at (7.5,0) {$R(k,x)$};
\node[nfstep] at (10,0) {$\mathrm{Inv}(k,y)=\bot$};
\node[nfstep] at (12.5,0) {no query to\\$R$ or $\mathrm{Inv}$};
\draw[->,dashed] (0,1.95) -- (0,0);
\draw[->,dashed] (2.5,1.95) -- (2.5,0);
\draw[->,thick] (5,1.95) -- node[right,lbl] {$m_1$} (5,0);
\draw[->,dashed] (7.5,0.45) -- (7.5,2.4);
\draw[->,dashed] (10,0.45) -- (10,2.4);
\draw[->,thick] (12.5,0.45) -- node[right,lbl] {$m_2$} (12.5,2.4);
\end{tikzpicture}
\caption{The first two rounds of a rewritten protocol.
Each round of the original protocol is split into three steps, and each box shows the queries made in that step.
Here $\mathrm{Inv}(k,y)=x$ means that the query to $\mathrm{Inv}$ on $(k,y)$ returns $x$.
The values of $k$, $x$, and $y$ may differ between steps.
Dashed arrows are empty messages.}
\label{fig:overview-normal-form}
\end{figure}
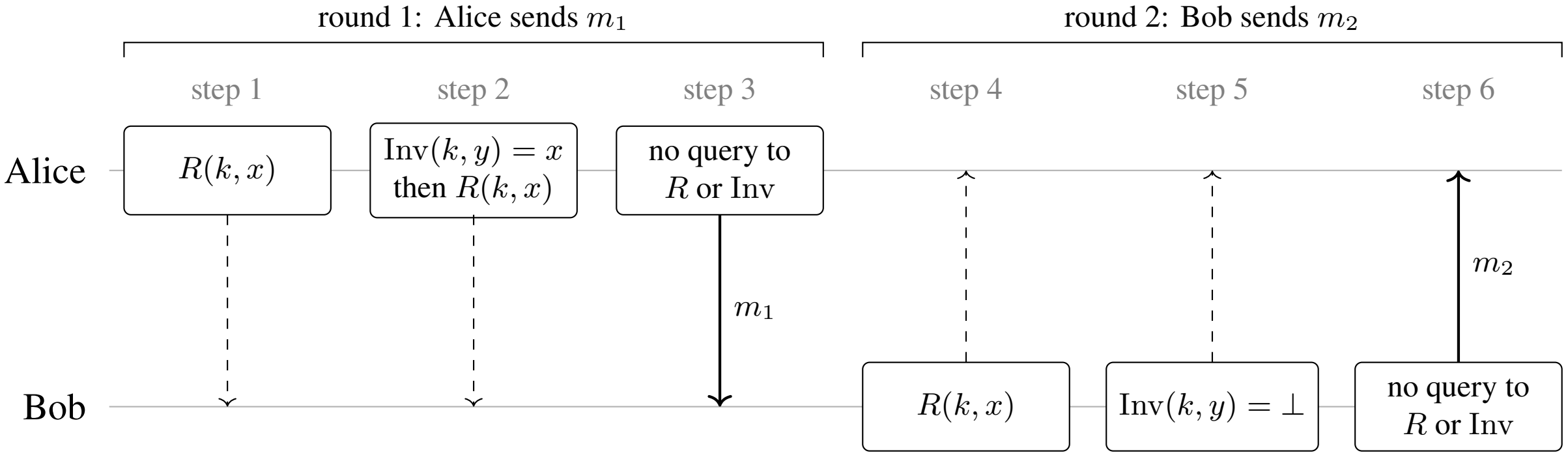

To construct Eve's attack, we first split the original protocol into steps, one for each query and one for each message, so that Eve can act between any two queries of the parties, as in \cref{fig:overview-normal-form}.
If a party queries $R$ in the original protocol, then the step consists of this query.
If a party queries $\mathrm{Inv}$ on $(k,y)$ and obtains $x\ne\bot$, then the party subsequently queries $R$ on $(k,x)$ in the same step.
Thus, every codeword known to a party appears in that party's view as an answer of $R$.
Eve follows the same rule and queries $R$ on $(k,x)$ whenever she obtains $x\ne\bot$ from $\mathrm{Inv}(k,y)$.
Eve also queries $R$ in advance on all inputs so short that only polynomially many exist, leaving only inputs long enough for codewords to be sparse.

After each step, Eve chooses her queries assuming an event $\mathsf{Good}$, which we later show to hold with high probability.
It consists of two conditions.
The first condition is that for every query to $\mathrm{Inv}$ on $(k,y)$ made so far, the ball $B(y)$ of strings within distance $10\delta n$ of $y$ contains at most one codeword for $k$.
The second condition is that Eve has queried $R$ on every input that both Alice and Bob have queried.
Under the first condition, the answer $\bot$ to a query to $\mathrm{Inv}$ on $(k,y)$ means that $B(y)$ contains no codeword for $k$, and the second condition excludes the correlation that arises in the random oracle model.
Let $\cD^{\view_E}$ be the distribution of the pair $(\view_A,\view_B)$ of Alice's and Bob's views conditioned on Eve's view $\view_E$ and $\mathsf{Good}$.
Consider an input $(k,x)$ that Alice or Bob has queried to $R$ but Eve has not.
Eve learns the codeword $R(k,x)$ if she queries $R$ on $(k,x)$ or $\mathrm{Inv}$ on $(k,y)$ with $R(k,x)\in B(y)$.
We call a query heavy if, for a pair of views drawn from $\cD^{\view_E}$, it lets Eve learn such a codeword with probability at least a fixed small inverse polynomial.
Eve makes heavy queries until none remain.
She aborts if she has made too many heavy queries, namely more than a fixed polynomial number.

When no heavy query remains at the end of the protocol, Eve samples Alice's view from $\cD^{\view_E}$ and outputs the key computed from it.
Finding a heavy query and sampling Alice's view can be done in polynomial space, so Eve runs in polynomial time with the PSPACE oracle $L$.

\paragraph{Approximate independence.}
As in the random oracle model, if $\view_A$ and $\view_B$ are almost independent under $\cD^{\view_E}$, then Eve's key matches Bob's key with almost the same probability as Alice's key.
We therefore show that if no heavy query remains, then $\view_A$ and $\view_B$ are almost independent, that is, $\cD^{\view_E}$ is close to the product of its marginals.
Under $\mathsf{Good}$, the codewords unknown to Eve in the two views belong to different inputs, so the views would be independent if no constraint involved both of them.
However, there are two such constraints.
First, since every input found by $\mathrm{Inv}$ is then queried to $R$, the codewords that no party has queried must lie outside the balls of both Alice's and Bob's queries to $\mathrm{Inv}$.
Second, the two views must be compatible, that is, they can occur at the same time under $\mathsf{Good}$.
For example, if Alice receives $\bot$ from $\mathrm{Inv}(k,y)$, then any codeword for $k$ that Bob obtains must lie outside $B(y)$.

The first constraint has almost no effect because codewords are sparse.
As in the proof of adaptive robustness, for every pair of views, the codewords that no party has queried lie outside these balls with high probability even if we do not impose the constraint.
Hence, the distribution $\widetilde{\cD}^{\view_E}$ obtained from $\cD^{\view_E}$ by ignoring the first constraint is close to $\cD^{\view_E}$.
Moreover, since only the second constraint involves both views in $\widetilde{\cD}^{\view_E}$, there exist functions $\alpha$ and $\beta$ such that
\begin{align}
\widetilde{\cD}^{\view_E}(\view_A,\view_B) \propto \alpha(\view_A)\cdot\beta(\view_B)\cdot\mathbf{1}[\text{$\view_A$ and $\view_B$ are compatible}].
\label{eq:overview-proxy}
\end{align}

The second constraint, that is, the condition that the two views are compatible, also has little effect.
To see this, sample Alice's view and Bob's view independently from the marginals of $\cD^{\view_E}$.
The two views may contradict each other.
For example, Bob's view may contain a codeword $R(k,x)\in B(y)$ unknown to Eve, while Alice's view contains the answer $\bot$ to a query to $\mathrm{Inv}$ on $(k,y)$.
In general, if a query in Alice's view contradicts a codeword in Bob's view, then Eve would learn this codeword by making the same query.
Since Bob's view is sampled independently of this query, such a query would be heavy if a contradiction were likely.
Since we assume that no heavy query remains, a contradiction is unlikely for each query.
The same holds with the roles of Alice and Bob exchanged.
Since each view contains only polynomially many queries, the two views are almost always compatible.
Since the last factor in \cref{eq:overview-proxy} is the only part of $\widetilde{\cD}^{\view_E}$ that is not of product form, this implies that $\widetilde{\cD}^{\view_E}$ is close to the product of its marginals.
Therefore, $\cD^{\view_E}$ is also close to the product of its marginals.

\paragraph{Failure probability.}
The approximate independence above assumes that $\mathsf{Good}$ holds and that no heavy query remains.
We still need to show that both assumptions are true in the real execution with high probability.
The argument follows the attacks in the random oracle model~\cite{STOC:ImpRud89,JC:BarMah17}.

We first show by induction on the steps that $\mathsf{Good}$ holds throughout the protocol with high probability.
Suppose that $\mathsf{Good}$ holds and no heavy query remains after some step, so that Alice's view and Bob's view are almost independent.
Then Alice's next query rarely gives Alice a codeword that Bob knows but Eve does not, since otherwise such a query would be heavy.
The same holds for Bob.
Thus, the second condition of $\mathsf{Good}$ still holds after the next step except with small probability.
The first condition also rarely fails, because codewords are sparse and far apart from each other.
Once Eve has made all heavy queries, the two views are almost independent again, and the argument repeats until the end of the protocol.

We next show that Eve rarely aborts, which means that no heavy query remains after each step.
Each heavy query gives Eve a new codeword known to Alice or Bob with noticeable probability, and Alice and Bob know only polynomially many codewords.
Hence, heavy queries run out after polynomially many queries with high probability.
At the end of the protocol, the two views are almost independent, and, as in the random oracle model, Eve's key matches Bob's key with almost the same probability as Alice's key.
Since Alice's and Bob's keys agree with overwhelming probability, Eve breaks the key agreement.

\section{Preliminaries}
\label{sec:preliminaries}

This section fixes notation and recalls key agreement and pseudorandom codes, the two primitives separated in this paper.

For distributions $P$ and $Q$ on a finite set $\Omega$, their statistical distance is $\mathrm{SD}(P,Q)\coloneqq\frac12\sum_{z\in\Omega}|P(z)-Q(z)|$.
The support of $P$ is $\Support(P)\coloneqq\{z\in\Omega:P(z)>0\}$.
The binary entropy function is $h_2(u)\coloneqq-u\log_2u-(1-u)\log_2(1-u)$.
For equal-length strings $y,z$, $d_H(y,z)$ denotes the number of positions in which they differ.
For an algorithm $\cA$ and an oracle $\cO$, $\cA^{\cO}$ denotes $\cA$ with oracle access to $\cO$.
A primitive exists relative to $\cO$ if some algorithms satisfy its definition with oracle access to $\cO$.
Here, every algorithm in the definition, including adversaries and eavesdroppers, is given oracle access to $\cO$.

We often use the following lemma.

\begin{lemma}
\label{lem:hamming-ball}
For every $m\ge1$, $\rho\in(0,1/2]$, and $y\in\bit^m$, we have $|\{z\in\bit^m:d_H(y,z)\le\rho m\}|\le2^{h_2(\rho)m}$.
\end{lemma}
\begin{proof}[Proof of \cref{lem:hamming-ball}]
Since $\rho\le1/2$, we have $\rho^i(1-\rho)^{m-i}\ge\rho^{\rho m}(1-\rho)^{(1-\rho)m}=2^{-h_2(\rho)m}$ for every $i\le\rho m$.
Hence
\begin{align}
1=\sum_{i=0}^m\binom mi\rho^i(1-\rho)^{m-i}\ge\sum_{i\le\rho m}\binom mi\rho^i(1-\rho)^{m-i}\ge|\{z\in\bit^m:d_H(y,z)\le\rho m\}|\,2^{-h_2(\rho)m}.
\end{align}
\end{proof}

\subsection{Cryptographic primitives}
\label{subsec:crypto-tools}

We recall key agreement.
A two-party protocol $\Pi$ consists of two uniform PPT algorithms called Alice and Bob.
They receive $1^\secp$, where $\secp$ is the security parameter, exchange polynomially many messages, and output private keys $K_A\in\bit$ and $K_B\in\bit$, respectively.
We write $(K_A,K_B,\tau)\gets\Pi(1^\secp)$, where $\tau$ is the transcript, that is, the sequence of exchanged messages.

\begin{definition}[Key agreement]
\label{def:key-agreement}
A two-party protocol $\Pi$ is a key-agreement protocol if it satisfies the following conditions.

\begin{itemize}

\item Correctness:
\begin{align}
\Pr\bigl[K_A=K_B : (K_A,K_B,\tau)\gets\Pi(1^\secp)\bigr]\ge1-\negl(\secp).
\end{align}

\item Security: For every uniform PPT eavesdropper $E$,
\begin{align}
\Pr\bigl[E(1^\secp,\tau)=K_A : (K_A,K_B,\tau)\gets\Pi(1^\secp)\bigr]\le\frac{1}{2}+\negl(\secp).
\end{align}
\end{itemize}
\end{definition}

We next recall secret-key pseudorandom codes, two notions of robustness, and two known transformations that turn a single-bit adaptively robust PRC into an ideal robust PRC with high rate.

\begin{definition}[Secret-key PRC \cite{C:ChrGun24}]
\label{def:prc-syntax}
\label{def:prc-soundness}
\label{def:prc-pseudorandomness}
    Let $\ell,m:\N\to\N$ be polynomials.
    An $(\ell,m)$ secret-key pseudorandom error-correcting code (PRC) is a tuple of algorithms $(\KeyGen,\Enc,\Dec)$ with the following syntax.

    \begin{itemize}

        \item $\KeyGen$: a PPT algorithm that takes $1^\secp$ and outputs a secret key $\sk$.

        \item $\Enc$: a PPT algorithm that takes a secret key $\sk$ and a plaintext $x\in\bit^{\ell(\secp)}$, and outputs a ciphertext $c\in\bit^{m(\secp)}$.

        \item $\Dec$: a deterministic polynomial-time algorithm that takes a secret key $\sk$ and a string $c\in\bit^{m(\secp)}$, and outputs $x\in\bit^{\ell(\secp)}$ or $\bot$.
    \end{itemize}
    The rate of the PRC is $\ell(\secp)/m(\secp)$, and a single-bit PRC is a PRC with $\ell=1$.

    \textbf{Soundness:} The PRC is sound if, for every fixed $c\in\bit^{m(\secp)}$,
    \begin{align}
        \Pr[\Dec(\sk,c)=\bot:\sk\gets\KeyGen(1^\secp)]\ge1-\negl(\secp).
    \end{align}

    \textbf{Pseudorandomness:} The PRC is pseudorandom if, for every uniform PPT adversary $\cA$,
    \begin{align}
        \bigg|
         \Pr_{\sk\gets\KeyGen(1^\secp)}[1\gets\cA^{\Enc_\sk}(1^\secp)]
         -\Pr[1\gets\cA^{\cU}(1^\secp)]
        \bigg|
        \le\negl(\secp),
    \end{align}
    where $\Enc_\sk$ and $\cU$ are defined as follows.

    \begin{itemize}

        \item For each $\sk$, the oracle $\Enc_\sk$, on input $x\in\bit^{\ell(\secp)}$, runs $y\gets\Enc(\sk,x)$ and outputs $y$.

        \item On each query, for any input, the oracle $\cU$ samples $y\gets\bit^{m(\secp)}$ and outputs $y$.
    \end{itemize}
\end{definition}

Both transformations below take as input a PRC with the following notion of robustness.
\begin{definition}[Adaptive robustness {\cite{STOC:AACDG25}}]
\label{def:adaptive-robustness}
    Let $\delta\in[0,1]$.
    Consider the following game $\mathsf{Rob}_{\cA}(1^\secp)$ for an $(\ell,m)$ secret-key PRC and an adversary $\cA$.

    \begin{itemize}

        \item The challenger samples $\sk\gets\KeyGen(1^\secp)$ and initializes an empty list.

        \item $\cA$ adaptively makes encryption queries $x$, and the challenger answers each query with $c\gets\Enc(\sk,x)$ using fresh randomness and stores $(x,c)$ in the list.

        \item $\cA$ outputs $y\in\bit^{m(\secp)}$, and the challenger computes $x'\gets\Dec(\sk,y)$.

        \item The game outputs $1$ if some $(x,c)$ in the list satisfies $d_H(y,c)\le\delta m(\secp)$ and $x'\ne x$, and outputs $0$ otherwise.
    \end{itemize}
    The PRC has adaptive $\delta$-robustness if, for every uniform PPT adversary $\cA$,
    \begin{align}
        \Pr[\mathsf{Rob}_{\cA}(1^\secp)=1]\le\negl(\secp).
    \end{align}
    A pseudorandom PRC with adaptive $\delta$-robustness is called an adaptively $\delta$-robust PRC.
\end{definition}

Ideal robustness compares the following real and ideal experiments for an $(\ell,m)$ secret-key PRC and a parameter $\delta\in[0,1]$.
In each experiment, an adversary $\cA$ receives $1^\secp$, adaptively queries the encryption and decryption oracles, and outputs a bit.
We denote this bit by $\mathsf{Real}_{\cA}(1^\secp)$ in the real experiment and by $\mathsf{Ideal}_{\cA}(1^\secp)$ in the ideal experiment.

\begin{framed}
\noindent\textbf{Real experiment}
\begin{description}

\item[Setup:] The challenger samples $\sk\gets\KeyGen(1^\secp)$.

\item[Encryption query:] On input $x\in\bit^{\ell(\secp)}$, the encryption oracle returns $\Enc(\sk,x)$.

\item[Decryption query:] On input $c\in\bit^{m(\secp)}$, the decryption oracle returns $\Dec(\sk,c)$.
\end{description}
\end{framed}

\begin{framed}
\noindent\textbf{Ideal experiment}
\begin{description}

\item[Setup:] The challenger initializes an empty list of recorded pairs shared by both oracles.

\item[Encryption query:] On input $x\in\bit^{\ell(\secp)}$, the encryption oracle samples an independent uniform $c\gets\bit^{m(\secp)}$, records $(x,c)$, and returns $c$.

\item[Decryption query:] On input $c\in\bit^{m(\secp)}$, the decryption oracle returns a uniformly sampled message from $\{x:(x,c')\text{ is recorded and }d_H(c,c')\le\delta m(\secp)\}$, or $\bot$ if this set is empty.
\end{description}
\end{framed}

\begin{definition}[Ideal robustness {\cite{STOC:AACDG25}}]\label{def:ideal-prc}
    An $(\ell,m)$ secret-key PRC has ideal $\delta$-robustness if, for every uniform PPT adversary $\cA$,
    \begin{align}
        \bigl|\Pr[\mathsf{Real}_{\cA}(1^\secp)=1]-\Pr[\mathsf{Ideal}_{\cA}(1^\secp)=1]\bigr|\le\negl(\secp).
    \end{align}
    A PRC with ideal $\delta$-robustness is called an ideal $\delta$-robust PRC.
\end{definition}

An ideal $\delta$-robust PRC is pseudorandom, since an adversary in the two experiments may make only encryption queries.

For secret-key codes, adaptive robustness is equivalent to the CPA robustness of \cite[Definition~3.5]{LSW26}, as noted there.
The following theorem is the CPA part of the proof of \cite[Theorem~4.1]{LSW26}.
That part applies \cite[Lemma~4.3]{LSW26} to the many-bit code of \cite[Theorem~3.13]{LSW26}.

\begin{theorem}[{\cite{LSW26}}]
\label{thm:lsw-rate}
Let $\delta,\varepsilon>0$ be constants with $\delta+\varepsilon<1/4$.
Suppose that there is a single-bit adaptively $(\delta+\varepsilon)$-robust PRC.
Then for every polynomial $\ell_0$ there are polynomials $\ell\ge\ell_0$ and $m$ and an $(\ell,m)$ adaptively $\delta$-robust PRC with $\ell(\secp)/m(\secp)\ge1-h_2(\delta)-\varepsilon$.
\end{theorem}

Since \cref{thm:lsw-rate} gives only adaptive robustness, we obtain ideal robustness with the following theorem.
\begin{theorem}[{\cite{STOC:AACDG25}}]
\label{thm:aac-ideal}
Let $\delta\in(0,1)$.
If there is an $(\ell,m)$ adaptively $\delta$-robust PRC, then there is an $(\ell-2\secp,m)$ ideal $\delta$-robust PRC.
\end{theorem}

Both transformations use the given PRC and a pseudorandom generator or pseudorandom function obtained from it only as black boxes, so they hold relative to every oracle.

\section{Separating oracle}
\label{sec:oracle}

We define an oracle consisting of a random function, a decoder for it, and a PSPACE oracle.
The first two components give a PRC, and the PSPACE oracle makes the learning attack on key agreement efficient.
Throughout the rest of the paper, we fix a constant $\delta\in(0,1/4)$.

\begin{construction}[Separating oracle]
\label{constr:oracle}
The oracle is $\cO=(R,\mathrm{Inv},L)$, where the three components are as follows.
\begin{itemize}

\item For each $n\ge1$, independently, $R(n,\cdot,\cdot)$ is a uniformly random function from $\bit^n\times\bit^n$ to $\bit^{10n}$.

\item For $n\ge1$, $k\in\bit^n$, and $y\in\bit^{10n}$, let $B(y)\coloneqq\{z\in\bit^{10n}:d_H(y,z)\le10\delta n\}$ and
\begin{align}
\mathrm{Inv}(n,k,y)\coloneqq
\begin{cases}
x & \text{if }\{x'\in\bit^n:R(n,k,x')\in B(y)\}=\{x\},\\
\bot & \text{otherwise}.
\end{cases}
\end{align}

\item $L$ is the membership oracle of an arbitrary PSPACE-complete language.
\end{itemize}
\end{construction}

Our main theorem is the following.
\begin{theorem}[Main theorem]
\label{thm:main-separation}
With probability one over the oracle $\cO$ of Construction~\ref{constr:oracle}, the following hold relative to $\cO$.
\begin{itemize}

\item For all constants $\delta'\in(0,\delta)$ and $\varepsilon>0$, there are polynomials $\ell,m$ and an $(\ell,m)$ ideal $\delta'$-robust PRC with $\ell(\secp)/m(\secp)\ge1-h_2(\delta')-\varepsilon$.

\item There is no uniform classical key-agreement protocol.
\end{itemize}
\end{theorem}

We construct the PRC in \cref{sec:robust-prc} and rule out key agreement in \cref{sec:key-agreement}.
The constant $\delta$ may be any constant below $1/4$.
Thus, for every $\delta'\in(0,1/4)$, choosing the oracle with $\delta>\delta'$ gives an ideal $\delta'$-robust PRC with rate approaching $1-h_2(\delta')$.

\begin{proof}[Proof of \cref{thm:main-separation}]
The theorem follows from \cref{cor:high-rate-prc,thm:no-key-agreement}, since the intersection of two probability-one sets of oracles has probability one.
\end{proof}

\section{Construction of PRCs}
\label{sec:robust-prc}

We first construct a single-bit adaptively $\delta$-robust PRC directly from the oracle $\cO$ of Construction~\ref{constr:oracle}.
We then raise its rate and obtain ideal robustness with \cref{thm:lsw-rate,thm:aac-ideal}, which gives the PRC part of \cref{thm:main-separation}.

\begin{construction}[PRC]
\label{constr:base-prc}

We construct PPT algorithms $(\KeyGen^{\cO},\Enc^{\cO},\Dec^{\cO})$ of a single-bit PRC with ciphertext length $m(\secp)=10\secp$ as follows.
\begin{itemize}

\item $\KeyGen^{\cO}$ samples $k \gets \bit^\secp$ uniformly.

\item $\Enc^{\cO}(k, b)$, for $b \in \bit$, samples $r \gets \bit^{\secp-1}$ uniformly and outputs $R(\secp, k, b \mathbin\Vert r)$.

\item $\Dec^{\cO}(k, y)$ outputs the first bit of $\mathrm{Inv}(\secp, k, y)$ if $\mathrm{Inv}(\secp, k, y)\ne\bot$, and outputs $\bot$ otherwise.
\end{itemize}
\end{construction}

\begin{theorem}[Adaptively robust PRC]
\label{thm:adaptive-prc}
With probability one over $\cO$, Construction~\ref{constr:base-prc} is a sound, single-bit adaptively $\delta$-robust PRC relative to $\cO$.
\end{theorem}

Applying \cref{thm:lsw-rate} and then \cref{thm:aac-ideal} to Construction~\ref{constr:base-prc}, we obtain an ideal robust PRC with high rate for almost every oracle.

\begin{corollary}[Ideal PRC with high rate]
\label{cor:high-rate-prc}
With probability one over $\cO$, for all constants $\delta'\in(0,\delta)$ and $\varepsilon>0$, there are polynomials $\ell,m$ and an $(\ell,m)$ ideal $\delta'$-robust PRC relative to $\cO$ with $\ell(\secp)/m(\secp)\ge1-h_2(\delta')-\varepsilon$.
\end{corollary}

\begin{proof}[Proof of \cref{cor:high-rate-prc}]
Fix an oracle $\cO$ for which \cref{thm:adaptive-prc} holds.
Fix constants $\delta' \in (0,\delta)$ and $\varepsilon \in (0,1)$, which suffices since the conclusion for $\varepsilon$ implies it for every larger $\varepsilon$.
Since $\delta' + \min\{\varepsilon/2, \delta - \delta'\} \le \delta$ and adaptive robustness for a larger error rate implies adaptive robustness for a smaller one, Construction~\ref{constr:base-prc} is a single-bit adaptively $(\delta' + \min\{\varepsilon/2, \delta - \delta'\})$-robust PRC relative to $\cO$.
This error rate is below $1/4$ since $\delta<1/4$.
Apply \cref{thm:lsw-rate} with $\delta'$ in place of $\delta$, $\min\{\varepsilon/2, \delta - \delta'\}$ in place of $\varepsilon$, and $\ell_0(\secp) = \lceil 4\secp/\varepsilon \rceil$.
This gives polynomials $\ell$ and $m$ with $\ell(\secp) \ge 4\secp/\varepsilon$ and an $(\ell, m)$ adaptively $\delta'$-robust PRC relative to $\cO$ satisfying
\begin{align}
\frac{\ell(\secp)}{m(\secp)}
&\ge 1 - h_2(\delta') - \min\{\varepsilon/2, \delta - \delta'\} \notag\\
&\ge 1 - h_2(\delta') - \varepsilon/2.
\end{align}
Applying \cref{thm:aac-ideal} to this scheme gives an $(\ell - 2\secp, m)$ ideal $\delta'$-robust PRC relative to $\cO$.
Since $\ell(\secp) \ge 4\secp/\varepsilon$ implies $\ell(\secp) - 2\secp \ge (1 - \varepsilon/2)\ell(\secp)$, its rate satisfies
\begin{align}
\frac{\ell(\secp) - 2\secp}{m(\secp)}
&\ge (1 - \varepsilon/2)\frac{\ell(\secp)}{m(\secp)} \notag\\
&\ge (1 - \varepsilon/2)(1 - h_2(\delta') - \varepsilon/2) \notag\\
&= 1 - h_2(\delta') - \varepsilon + \frac{\varepsilon}{2} h_2(\delta') + \frac{\varepsilon^2}{4} \notag\\
&\ge 1 - h_2(\delta') - \varepsilon,
\end{align}
so $\ell - 2\secp$ and $m$ are the required polynomials.
This concludes the proof.
\end{proof}

The rest of this section proves \cref{thm:adaptive-prc}.
Consider the functions $R(\secp,k,\cdot)$ and $\mathrm{Inv}(\secp,k,\cdot)$ for a random key $k$.
We first show that, even given $\cO$, this pair cannot be distinguished from a uniformly random function $T$ paired with the function $\mathrm{Inv}_T$ defined below.
We use this fact in both \cref{subsec:base-prc-pr,subsec:base-prc-rob}.
For a function $T\colon\bit^\secp\to\bit^{10\secp}$, we define $\mathrm{Inv}_T\colon\bit^{10\secp}\to\bit^\secp\cup\{\bot\}$ by
\begin{align}
\mathrm{Inv}_T(y)\coloneqq
\begin{cases}
x & \text{if }\{x'\in\bit^\secp:T(x')\in B(y)\}=\{x\},\\
\bot & \text{otherwise}.
\end{cases}
\label{eq:base-prc:inv-t}
\end{align}

\begin{lemma}
\label{lem:base-prc-keyed}
Every adversary $\cA$ making at most $q$ queries in total satisfies
\begin{align}
\biggl|\Exp_{\cO}\Bigl[\Pr_{k}\bigl[1\gets\cA^{\cO,R(\secp,k,\cdot),\mathrm{Inv}(\secp,k,\cdot)}(1^\secp)\bigr]-\Pr_{T}\bigl[1\gets\cA^{\cO,T,\mathrm{Inv}_T}(1^\secp)\bigr]\Bigr]\biggr|\le q2^{-\secp},
\end{align}
where $k\gets\bit^\secp$ and $T\colon\bit^\secp\to\bit^{10\secp}$ is a uniformly random function.
\end{lemma}

\begin{proof}[Proof of \cref{lem:base-prc-keyed}]
The proof is the same as the standard proof that a keyed random oracle is a pseudorandom function \cite{CCS:BelRog93}.
Indeed, for each key $k'$, the function $\mathrm{Inv}(\secp,k',\cdot)$ is determined by $R(\secp,k',\cdot)$ alone in the same way as $\mathrm{Inv}_T$ is determined by $T$.
\end{proof}

\subsection{Pseudorandomness}
\label{subsec:base-prc-pr}

In this subsection, we prove that Construction~\ref{constr:base-prc} satisfies pseudorandomness.
Here, $\Enc^{\cO}_k$ and $\cU$ denote the oracles of \cref{def:prc-pseudorandomness} for Construction~\ref{constr:base-prc} relative to $\cO$, where $k\gets\bit^\secp$.
Using \cref{lem:base-prc-keyed}, we bound the distinguishing probability on average over $\cO$.

\begin{lemma}
\label{lem:base-prc-pr-average}
Every adversary $\cA$ making at most $q$ queries in total satisfies
\begin{align}
\biggl|\Exp_{\cO}\Bigl[\Pr_{k}\bigl[1\gets\cA^{\cO,\Enc^{\cO}_k}(1^\secp)\bigr]-\Pr\bigl[1\gets\cA^{\cO,\cU}(1^\secp)\bigr]\Bigr]\biggr|\le q^22^{-\secp}.
\end{align}
\end{lemma}

\begin{proof}[Proof of \cref{lem:base-prc-pr-average}]
Fix an adversary $\cA$ making at most $q$ queries in total.
For the hybrid argument, we define the following hybrids.
In the following, the {\color{red}red} text is the new step in the current hybrid.
\begin{itemize}

\item $\hybi{0}$: This is the pseudorandomness game with the oracle $\Enc^{\cO}_k$, where $\cO$ is also sampled.
Sample $\cO$ and $k \gets \bit^\secp$.
Answer each encryption query $b \in \bit$ with $R(\secp,k,b \mathbin\Vert r)$ for a fresh uniformly random $r \gets \bit^{\secp-1}$, and answer direct oracle queries using $\cO$.

\item $\hybi{1}$: This is the same as $\hybi{0}$ except for the following step.
{\color{red}Sample a uniformly random function $T \colon \bit^\secp \to \bit^{10\secp}$.
Answer each encryption query $b \in \bit$ with $T(b \mathbin\Vert r)$ for a fresh uniformly random $r \gets \bit^{\secp-1}$.}

\item $\hybi{2}$: This is the same as $\hybi{1}$ except for the following step.
{\color{red}Answer each encryption query with a fresh uniformly random string in $\bit^{10\secp}$.}
Note that this is the pseudorandomness game with the oracle $\cU$, where $\cO$ is also sampled.
\end{itemize}
For each $i$, let $\Pr[\hybi{i}=1]$ denote the probability that $\cA$ outputs $1$ in $\hybi{i}$.
Since the expectation in \cref{lem:base-prc-pr-average} equals $\Pr[\hybi{0}=1]-\Pr[\hybi{2}=1]$, our goal is to show $|\Pr[\hybi{0}=1]-\Pr[\hybi{2}=1]|\le q^22^{-\secp}$.
We compare adjacent hybrids as follows.
\begin{itemize}

\item $\hybi{0}$ and $\hybi{1}$: The difference between them lies in whether encryption queries are answered using $R(\secp,k,\cdot)$ or $T$.
Thus, by \cref{lem:base-prc-keyed}, we have
\begin{align}
|\Pr[\hybi{0}=1] - \Pr[\hybi{1}=1]| \le q 2^{-\secp}. \label{eq:base-prc-pr:hyb0-hyb1}
\end{align}

\item $\hybi{1}$ and $\hybi{2}$: The difference between them lies in whether encryption queries are answered with $T(b \mathbin\Vert r)$ or with fresh uniformly random strings.
Let $\mathsf{Bad}$ be the event that two encryption queries use the same string $b \mathbin\Vert r$.
The function $T$ is evaluated only at the strings of encryption queries.
Hence, unless $\mathsf{Bad}$ occurs, the answers in $\hybi{1}$ are fresh uniformly random strings as in $\hybi{2}$.
Thus, we have
\begin{align}
|\Pr[\hybi{1}=1] - \Pr[\hybi{2}=1]| \le \Pr[\mathsf{Bad}]. \label{eq:base-prc-pr:hyb1-hyb2-bad}
\end{align}
Since each $r$ is uniformly random in $\bit^{\secp-1}$, two given encryption queries use the same string with probability at most $2^{-(\secp-1)}$.
By the union bound over the at most $q(q-1)/2$ pairs of encryption queries, we have
\begin{align}
\Pr[\mathsf{Bad}] \le q(q-1) 2^{-\secp}. \label{eq:base-prc-pr:bad}
\end{align}
From \cref{eq:base-prc-pr:hyb1-hyb2-bad,eq:base-prc-pr:bad}, we obtain
\begin{align}
|\Pr[\hybi{1}=1] - \Pr[\hybi{2}=1]| \le q(q-1) 2^{-\secp}. \label{eq:base-prc-pr:hyb1-hyb2}
\end{align}
\end{itemize}
From \cref{eq:base-prc-pr:hyb0-hyb1,eq:base-prc-pr:hyb1-hyb2}, we obtain
\begin{align}
|\Pr[\hybi{0}=1] - \Pr[\hybi{2}=1]| \le q 2^{-\secp} + q(q-1) 2^{-\secp} = q^2 2^{-\secp},
\end{align}
which concludes the proof.
\end{proof}

We next show that the distinguishing probability is small for all but a small fraction of oracles $\cO$.

\begin{lemma}
\label{lem:base-prc-pr-fixed}
For every uniform PPT adversary $\cA$ and all sufficiently large $\secp$,
\begin{align}
\Pr_{\cO}\biggl[\Bigl|\Pr_{k}\bigl[1\gets\cA^{\cO,\Enc^{\cO}_k}(1^\secp)\bigr]-\Pr\bigl[1\gets\cA^{\cO,\cU}(1^\secp)\bigr]\Bigr|>2^{-\secp/4}\biggr]\le2^{-\secp/4}.
\end{align}
\end{lemma}

\begin{proof}[Proof of \cref{lem:base-prc-pr-fixed}]
For an adversary $\cA$ and an oracle $\cO$, we define
\begin{align}
\Adv_{\cA}(\cO)\coloneqq\Pr_{k}\bigl[1\gets\cA^{\cO,\Enc^{\cO}_k}(1^\secp)\bigr]-\Pr\bigl[1\gets\cA^{\cO,\cU}(1^\secp)\bigr].
\end{align}
Fix a uniform PPT adversary $\cA$, and let $q$ be a polynomial bound on the number of its queries.
Since $\Adv_{\cA}(\cO)$ can take both signs, we bound $\Adv_{\cA}(\cO)^2$ on average over $\cO$ instead, following the double-run trick \cite{TCC:DodYu13}.
We define the following adversary $\cA'$, which is given $\cO$ and an encryption oracle.
\begin{itemize}

\item Run $\cA$ using the supplied encryption oracle and $\cO$ to obtain a bit $b \in \bit$.

\item Run $\cA$ a second time with fresh internal randomness, answering its direct oracle queries using $\cO$.
If $b = 1$, sample a fresh key $k' \gets \bit^\secp$ and answer its encryption queries using $\Enc^{\cO}(k',\cdot)$.
If $b = 0$, answer each of its encryption queries with a fresh uniformly random string in $\bit^{10\secp}$.

\item Output the bit produced by the second run of $\cA$.
\end{itemize}
Since the two runs of $\cA$ are independent given $b$, we have
\begin{align}
\Adv_{\cA'}(\cO) = \Adv_{\cA}(\cO)^2.
\end{align}
Since $\cA'$ makes at most $2q$ queries in total, applying \cref{lem:base-prc-pr-average} to $\cA'$, we have
\begin{align}
\Exp_{\cO}\bigl[\Adv_{\cA}(\cO)^2\bigr] \le 4 q^2 2^{-\secp}.
\end{align}
Therefore, applying Markov's inequality, we obtain
\begin{align}
\Pr_{\cO}\bigl[|\Adv_{\cA}(\cO)| > 2^{-\secp/4}\bigr] \le 2^{\secp/2} \Exp_{\cO}\bigl[\Adv_{\cA}(\cO)^2\bigr] \le 4 q^2 2^{-\secp/2} \le 2^{-\secp/4}
\end{align}
for all sufficiently large $\secp$, since $q$ is polynomial in $\secp$.
This concludes the proof.
\end{proof}

\subsection{Adaptive robustness}
\label{subsec:base-prc-rob}

In this subsection, we prove that Construction~\ref{constr:base-prc} satisfies adaptive $\delta$-robustness.
Here, $\mathsf{Rob}_{\cA^{\cO}}(1^\secp)$ denotes the game of \cref{def:adaptive-robustness} for Construction~\ref{constr:base-prc} relative to $\cO$.
We first bound the probability that $\mathsf{Rob}_{\cA^{\cO}}(1^\secp)$ outputs $1$ on average over $\cO$.

\begin{lemma}
\label{lem:base-prc-rob-average}
There exists a constant $\gamma>0$ such that every adversary $\cA$ making at most $q$ queries in total satisfies
\begin{align}
\Exp_{\cO}\Bigl[\Pr\bigl[\mathsf{Rob}_{\cA^{\cO}}(1^\secp)=1\bigr]\Bigr]\le 3(q+1)^22^{-\gamma \secp}.
\end{align}
\end{lemma}

\begin{proof}[Proof of \cref{lem:base-prc-rob-average}]
Fix an adversary $\cA$ making at most $q$ queries in total.
For the hybrid argument, we define the following hybrids.
In the following, the {\color{red}red} text is the new step in the current hybrid.
\begin{itemize}

\item $\hybi{0}$: This is $\mathsf{Rob}_{\cA^{\cO}}(1^\secp)$, where $\cO$ is also sampled.
Sample $\cO$ and $k \gets \bit^\secp$.
Run $\cA$, answering direct oracle queries using $\cO$.
Answer each encryption query $b \in \bit$ with $c = R(\secp,k,b \mathbin\Vert r)$ for a fresh uniformly random $r \gets \bit^{\secp-1}$ and record $(b,c)$.
When $\cA$ outputs $y$, output $1$ if some recorded $(b,c)$ satisfies $d_H(y,c)\le10\delta \secp$ and $\mathrm{Inv}(\secp,k,y)$ is $\bot$ or has first bit different from $b$.
Otherwise, output $0$.

\item $\hybi{1}$: This is the same as $\hybi{0}$ except for the following step.
{\color{red}Sample a uniformly random function $T \colon \bit^\secp \to \bit^{10\secp}$.
Answer each encryption query $b$ with $c = T(b \mathbin\Vert r)$.
Use $\mathrm{Inv}_T(y)$ in place of $\mathrm{Inv}(\secp,k,y)$ in the final check.}
Direct oracle queries are still answered using $\cO$.
\end{itemize}
For each $i$, let $\Pr[\hybi{i}=1]$ denote the probability that $\hybi{i}$ outputs $1$.
Since $m(\secp)=10\secp$ and $\Dec^{\cO}(k,y)$ is the first bit of $\mathrm{Inv}(\secp,k,y)$ or $\bot$, the probability $\Pr[\hybi{0}=1]$ equals the left-hand side of the lemma.

We first compare $\hybi{0}$ and $\hybi{1}$.
Since $\cA$ makes at most $q$ queries and the hybrids make one more query to decode $y$, by \cref{lem:base-prc-keyed}, we have
\begin{align}
|\Pr[\hybi{0}=1] - \Pr[\hybi{1}=1]| \le (q+1) 2^{-\secp}. \label{eq:base-prc-rob:hyb0-hyb1}
\end{align}

We next bound $\Pr[\hybi{1}=1]$.
Let $S\subseteq\bit^\secp$ denote the set of strings $b \mathbin\Vert r$ used by the encryption queries in $\hybi{1}$.
Suppose that $\hybi{1}$ outputs $1$.
Then some string $a = b \mathbin\Vert r \in S$ satisfies $T(a) \in B(y)$, and $\mathrm{Inv}_T(y)$ is $\bot$ or has first bit different from $b$.
Hence, $\mathrm{Inv}_T(y)\ne a$.
By the definition of $\mathrm{Inv}_T$ in \cref{eq:base-prc:inv-t}, this means that the ball $B(y)$ also contains $T(a')$ for some $a'\ne a$.
If $a' \in S$, then $d_H(T(a), T(a')) \le d_H(T(a),y)+d_H(y,T(a')) \le 20\delta \secp$.
Thus, depending on whether $a' \in S$, one of the following events occurs.
\begin{itemize}

\item $\mathsf{Close}$: Two distinct strings $a, a' \in S$ satisfy $d_H(T(a), T(a')) \le 20\delta \secp$.

\item $\mathsf{Fresh}$: Some $a' \in \bit^\secp \setminus S$ satisfies $T(a') \in B(y)$.
\end{itemize}
Thus, we have
\begin{align}
\Pr[\hybi{1}=1] \le \Pr[\mathsf{Close}] + \Pr[\mathsf{Fresh}]. \label{eq:base-prc-rob:hyb1}
\end{align}
These two probabilities are bounded by the following claim.
\begin{claim}
\label{clm:base-prc-close-fresh}
We have
\begin{align}
\Pr[\mathsf{Close}] \le q^2 2^{-10(1-h_2(2\delta))\secp},
\quad\text{and}\quad
\Pr[\mathsf{Fresh}] \le 2^{-\secp/2}.
\end{align}
\end{claim}
We prove the claim later.
From \cref{eq:base-prc-rob:hyb0-hyb1,eq:base-prc-rob:hyb1} and \cref{clm:base-prc-close-fresh}, we obtain
\begin{align}
\Pr[\hybi{0}=1]
&\le (q+1) 2^{-\secp} + q^2 2^{-10(1-h_2(2\delta))\secp} + 2^{-\secp/2} \notag\\
&\le 3(q+1)^2 2^{-\gamma \secp},
\end{align}
where $\gamma\coloneqq\min\{1/2,\,10(1-h_2(2\delta))\}$.
The constant $\gamma$ is positive since $2\delta<1/2$.
\end{proof}

It remains to prove \cref{clm:base-prc-close-fresh}.

\begin{proof}[Proof of \cref{clm:base-prc-close-fresh}]
Since $\cA$ accesses $T$ only through its encryption queries to the challenger, $T$ is evaluated only at the strings in $S$ before $\mathrm{Inv}_T(y)$ is queried.
Thus, for each $a\in\bit^\secp$, the output $T(a)$ is uniformly random given the execution before $T$ is first evaluated at $a$.
Moreover, the outputs $T(a')$ for $a'\in\bit^\secp\setminus S$ are independent and uniformly random given the execution of $\cA$, including $y$.

We first bound $\Pr[\mathsf{Close}]$.
Fix $i<j$, let $a_i$ and $a_j$ be the strings used in the $i$-th and $j$-th encryption queries, and suppose that $a_j$ is not used before the $j$-th query.
The output $T(a_j)$ is uniformly random given the execution before the $j$-th query.
In particular, it is uniformly random given $T(a_i)$.
Since $2\delta < 1/2$, a Hamming ball of radius $20\delta \secp$ in $\bit^{10\secp}$ contains at most $2^{10h_2(2\delta)\secp}$ strings by \cref{lem:hamming-ball}.
Thus, $T(a_i)$ and $T(a_j)$ are within distance $20\delta \secp$ with probability at most $2^{-10(1-h_2(2\delta))\secp}$.
By the union bound over the at most $q^2$ pairs of encryption queries, we obtain
\begin{align}
\Pr[\mathsf{Close}] \le q^2 2^{-10(1-h_2(2\delta))\secp}.
\end{align}

We next bound $\Pr[\mathsf{Fresh}]$.
By \cref{lem:hamming-ball}, we have $|B(y)| \le 2^{10 h_2(\delta) \secp}$.
Thus, each $a' \in \bit^\secp \setminus S$ satisfies $T(a') \in B(y)$ with probability at most $2^{-10(1-h_2(\delta))\secp}$.
By the union bound over the at most $2^\secp$ strings $a' \in \bit^\secp \setminus S$, we obtain
\begin{align}
\Pr[\mathsf{Fresh}] \le 2^{\secp - 10(1-h_2(\delta))\secp} \le 2^{-\secp/2},
\end{align}
where the second inequality holds because $h_2(\delta) < h_2(1/4) < 17/20$.
This concludes the proof.
\end{proof}

We next show that $\mathsf{Rob}_{\cA^{\cO}}(1^\secp)$ outputs $1$ with small probability for all but a small fraction of oracles $\cO$.

\begin{lemma}
\label{lem:base-prc-rob-fixed}
Let $\gamma>0$ be the constant in \cref{lem:base-prc-rob-average}.
For every uniform PPT adversary $\cA$ and all sufficiently large $\secp$,
\begin{align}
\Pr_{\cO}\Bigl[\Pr\bigl[\mathsf{Rob}_{\cA^{\cO}}(1^\secp)=1\bigr]>2^{-\gamma \secp/2}\Bigr]\le2^{-\gamma \secp/4}.
\end{align}
\end{lemma}

\begin{proof}[Proof of \cref{lem:base-prc-rob-fixed}]
Fix a uniform PPT adversary $\cA$, and let $q$ be a polynomial bound on the number of its queries.
Applying Markov's inequality and \cref{lem:base-prc-rob-average}, we obtain
\begin{align}
\Pr_{\cO}\Bigl[\Pr\bigl[\mathsf{Rob}_{\cA^{\cO}}(1^\secp)=1\bigr]>2^{-\gamma \secp/2}\Bigr] \le 2^{\gamma \secp/2}\Exp_{\cO}\Bigl[\Pr\bigl[\mathsf{Rob}_{\cA^{\cO}}(1^\secp)=1\bigr]\Bigr] \le 3(q+1)^2 2^{-\gamma \secp/2} \le 2^{-\gamma \secp/4}
\end{align}
for all sufficiently large $\secp$, since $q$ is polynomial in $\secp$.
This concludes the proof.
\end{proof}

\subsection{Soundness}
\label{subsec:base-prc-sound}

In this subsection, we prove that Construction~\ref{constr:base-prc} satisfies soundness.

\begin{lemma}
\label{lem:base-prc-sound}
With probability one over $\cO$, Construction~\ref{constr:base-prc} satisfies soundness.
\end{lemma}

\begin{proof}[Proof of \cref{lem:base-prc-sound}]
Fix $\secp$ and $y\in\bit^{10\secp}$.
For each key $k\in\bit^\secp$, let $X_k$ be the indicator that $R(\secp,k,x)\in B(y)$ for some $x\in\bit^\secp$.
If $\Dec^{\cO}(k,y)\ne\bot$, then $\mathrm{Inv}(\secp,k,y)\ne\bot$, and hence $X_k=1$.
Since $|B(y)|\le2^{10h_2(\delta)\secp}$ by \cref{lem:hamming-ball} and $h_2(\delta)<h_2(1/4)<17/20$, the union bound over $x$ gives $\Pr_{\cO}[X_k=1]\le2^\secp2^{10h_2(\delta)\secp}2^{-10\secp}\le2^{-\secp/2}$.
The tables $R(\secp,k,\cdot)$ for distinct $k$ are independent, so the indicators $X_k$ are independent and their sum has expectation at most $2^{\secp/2}$.
The Chernoff bound states that $\Pr[X\ge t]\le2^{-t}$ for every sum $X$ of independent indicators and every $t\ge6\Exp[X]$.
Thus, for all sufficiently large $\secp$, we have
\begin{align}
\Pr_{\cO}\Bigl[\sum_{k\in\bit^\secp}X_k\ge2^{3\secp/4}\Bigr]\le2^{-2^{3\secp/4}}.
\end{align}
By the union bound over the $2^{10\secp}$ strings $y$, the probability over $\cO$ that some $y$ satisfies $\sum_kX_k\ge2^{3\secp/4}$ is at most $2^{10\secp-2^{3\secp/4}}$.
Since $\sum_{\secp=1}^{\infty}2^{10\secp-2^{3\secp/4}}<\infty$, by the Borel--Cantelli lemma, with probability one over $\cO$, for all sufficiently large $\secp$, every $y\in\bit^{10\secp}$ satisfies $\sum_kX_k<2^{3\secp/4}$.
For such $\secp$ and $y$, we have $\Pr_k[\Dec^{\cO}(k,y)\ne\bot]\le2^{3\secp/4}/2^\secp=2^{-\secp/4}$.
Since $2^{-\secp/4}$ is negligible in $\secp$, Construction~\ref{constr:base-prc} satisfies soundness relative to every $\cO$ in this probability-one event, which concludes the proof.
\end{proof}

\subsection{Putting everything together}
\label{subsec:base-prc-almost-every}

In this subsection, we prove \cref{thm:adaptive-prc} from \cref{lem:base-prc-pr-fixed,lem:base-prc-rob-fixed,lem:base-prc-sound}.

\begin{proof}[Proof of \cref{thm:adaptive-prc}]
Fix a uniform PPT adversary $\cA$.
Let $\gamma>0$ be the constant in \cref{lem:base-prc-rob-average}.
By \cref{lem:base-prc-pr-fixed,lem:base-prc-rob-fixed}, for all sufficiently large $\secp$, the probability over $\cO$ that one of the two events in these lemmas occurs is at most $2^{-\secp/4}+2^{-\gamma \secp/4}$.
Since $\sum_{\secp=1}^{\infty} (2^{-\secp/4}+2^{-\gamma \secp/4}) < \infty$, by the Borel--Cantelli lemma, with probability one over $\cO$, these events occur for only finitely many $\secp$.
Since $2^{-\secp/4}$ and $2^{-\gamma \secp/2}$ are negligible in $\secp$, with probability one over $\cO$, the probabilities bounded in \cref{def:prc-pseudorandomness,def:adaptive-robustness} are negligible in $\secp$ for $\cA$.
By \cref{lem:base-prc-sound}, with probability one over $\cO$, Construction~\ref{constr:base-prc} also satisfies soundness relative to $\cO$.
Therefore, Construction~\ref{constr:base-prc} satisfies soundness, pseudorandomness, and adaptive $\delta$-robustness relative to $\cO$, which concludes the proof.
\end{proof}

\section{Breaking key agreement}
\label{sec:key-agreement}

This section proves the second part of \cref{thm:main-separation}.

\begin{theorem}[No key agreement]
\label{thm:no-key-agreement}
With probability one over $\cO$, no key-agreement protocol exists relative to $\cO$.
\end{theorem}

We adapt the learning attacks of Impagliazzo and Rudich and of Barak and Mahmoody for the random oracle \cite{STOC:ImpRud89,JC:BarMah17} to the oracle of Construction~\ref{constr:oracle}.
Our eavesdropper succeeds on average over the oracle, and \cref{subsec:almost-every-oracle} extends this to almost every oracle.
For simplicity, we refer to the query $(n,k,x)$ to $R$ as the query $R(n,k,x)$, and to the query $(n,k,y)$ to $\mathrm{Inv}$ as the query $\mathrm{Inv}(n,k,y)$.

\subsection{Normal form of protocols}
\label{subsec:normal-form}

Our attack analyzes a protocol one query to $R$ or $\mathrm{Inv}$ at a time.
\begin{definition}[Normal form]
\label{def:normal-form}
Let $q$ be a polynomial in the security parameter $\secp$.
A two-party protocol $\Pi^{\cO}$ is in normal form with $q$ if it satisfies the following conditions.
\begin{itemize}

\item There are at most $q$ steps, and the party acting in each step is fixed in advance.

\item In each step, the acting party makes at most one of the following.
\begin{itemize}

\item A query $R(n,k,x)$.

\item A query $\mathrm{Inv}(n,k,y)$, followed by the query $R(n,k,x)$ if the answer is some $x\ne\bot$.
\end{itemize}
The acting party may also make polynomially many queries to the PSPACE oracle $L$, and it then sends one possibly empty message.

\item After the last step, each party outputs its key without querying $R$ or $\mathrm{Inv}$.
\end{itemize}
\end{definition}

We can see that any two-party protocol can be written in normal form.

\begin{lemma}[Normal form]
\label{lem:normal-form}
For every two-party protocol $\Pi^{\cO}$, there are a polynomial $q$ and a protocol in normal form with $q$ whose keys are those of $\Pi^{\cO}$.
\end{lemma}
\begin{proof}[Proof of \cref{lem:normal-form}]
Inserting empty messages, we may assume that the protocol has a fixed number $r$ of rounds, in each of which a fixed party sends one message.
Let $t$ be a polynomial bound on the number of queries to $R$ and $\mathrm{Inv}$ that a party makes in one round or after the last round.
We split the computation of the sending party in each round into $t$ steps of that party, each satisfying the second condition of \cref{def:normal-form}.
Here, after each query $\mathrm{Inv}(n,k,y)$ that returns some $x\ne\bot$, we add the query $R(n,k,x)$, whose answer the party discards.
The last of these steps sends the message of the round, and the other steps send the empty message.
We also split the computation of each party after the last round into $t$ such steps, so that the rewritten protocol has at most $(r+2)t$ steps.
\Cref{fig:overview-normal-form} illustrates the first two rounds of a protocol rewritten in this way, where the input length $n$ is omitted.
Since $r$ and $t$ do not depend on the execution, the rewritten transcript is the original transcript with empty messages inserted at fixed positions, and the keys are those of the original protocol.
This completes the proof.
\end{proof}

The rewriting in the proof of \cref{lem:normal-form} only inserts empty messages at positions determined by the transcript.
Thus, an eavesdropper for the original protocol can insert these messages and run an eavesdropper for the rewritten protocol.
It therefore suffices to attack protocols in normal form.
From now on, fix a two-party protocol $\Pi$ in normal form with a polynomial $q$.

\subsection{The eavesdropper}
\label{subsec:eve}

This subsection constructs an eavesdropper Eve and states that she guesses Bob's key about as well as Alice does (\cref{thm:learning-attack}).
She repeatedly makes a query that is likely to give her the answer to a query to $R$ of Alice or Bob that she has not made.
Finally, she samples a view of Alice conditioned on her own view and outputs the key computed from it.
This overall strategy is the same as in the attacks of \cite{STOC:ImpRud89,JC:BarMah17}, but its analysis requires new arguments for our oracle.

Before constructing Eve, we introduce some notation.

\begin{definition}[View]
\label{def:view}
The view of Alice or Bob at a given time consists of its internal randomness, the transcript so far, and its queries to $R$ and $\mathrm{Inv}$ with their answers.
We consider eavesdroppers whose queries are determined by the transcript and their earlier answers.
The view of such an eavesdropper consists of the same items except for the internal randomness of Alice or Bob.
We write $\view_A$, $\view_B$, and $\view_E$ for the views of Alice, Bob, and the eavesdropper.
For a view $\view$, let $\mathrm{dom}_R(\view)$ be the set of inputs $(n,k,x)$ such that $\view$ contains the query $R(n,k,x)$.
\end{definition}

Let $C\coloneqq120/\min\{1/2,\,10(1-h_2(2\delta))\}$, which is a positive constant since $2\delta<1/2$, and let $n_0\coloneqq C\log_2q$.
For $n>n_0$ and fixed $k$ and $y$, the ball $B(y)$ rarely contains $R(n,k,x)$ for two inputs $x$.
The following event says that this never happens for the queries to $\mathrm{Inv}$ with $n>n_0$.
It also says that the eavesdropper has made every query $R(n,k,x)$ that both Alice and Bob have made.
\begin{definition}[Good]
\label{def:good}
At a given time, $\mathsf{Good}$ holds if the following two conditions hold.
\begin{itemize}

\item No collision has occurred so far.
Here, a query $\mathrm{Inv}(n,k,y)$ with $n>n_0$ by Alice, Bob, or the eavesdropper causes a collision if $\bigl|\{x\in\bit^n:R(n,k,x)\in B(y)\}\bigr|\ge2$.

\item $\mathrm{dom}_R(\view_A)\cap\mathrm{dom}_R(\view_B)\subseteq\mathrm{dom}_R(\view_E)$.
\end{itemize}
\end{definition}

Eve chooses her queries and her output using the following conditional distribution.
\begin{definition}[Conditional views]
\label{def:conditional-views}
Let $\view_E$ be a view of the eavesdropper such that $\view_E$ and $\mathsf{Good}$ occur together with positive probability over $\cO$ and the internal randomness of Alice and Bob.
We define $\cD^{\view_E}$ as the distribution of $(\view_A,\view_B)$ at the same time conditioned on $\view_E$ and $\mathsf{Good}$, and $\cD^{\view_E}_A$ and $\cD^{\view_E}_B$ as its marginals.
\end{definition}

The following weight measures how likely a query is to give Eve the answer to a query $R(n,k,x)$ of Alice or Bob that she has not made, that is, with $(n,k,x)\notin\mathrm{dom}_R(\view_E)$.
\begin{definition}[Heavy query]
\label{def:heavy}
Let $\view_E$ be a view of the eavesdropper for which $\cD^{\view_E}$ is defined.
The weight $w(Q)$ of a query $Q$ to $R$ or $\mathrm{Inv}$ with $n>n_0$ is the probability that $Q$, together with the following query to $R$, gives Eve the answer to a query to $R$ in $\view_A$ or $\view_B$ that she has not made.
Formally, it is
\begin{align}
w(Q)\coloneqq\Pr_{(\view_A,\view_B)\gets\cD^{\view_E}}\bigl[
&\text{$Q=R(n,k,x)$, or $Q=\mathrm{Inv}(n,k,y)$ with $R(n,k,x)\in B(y)$,}\notag\\
&\text{for some $(n,k,x)\in(\mathrm{dom}_R(\view_A)\cup\mathrm{dom}_R(\view_B))\setminus\mathrm{dom}_R(\view_E)$}\bigr].
\label{eq:query-weight}
\end{align}
We say that $Q$ is heavy at $\view_E$ if $w(Q)\ge q^{-6}$.
\end{definition}

Now we are ready to construct Eve.

\begin{construction}[Eve]
\label{constr:eve}
Eve first queries $R(n,k,x)$ for every $n\le n_0$ and $k,x\in\bit^n$.
Before the first step and after each step, she runs the following learning phase.
\begin{enumerate}

\item She adds the new message, if any, to $\view_E$.

\item\label{item:eve-abort} If $\view_E$ and $\mathsf{Good}$ have joint probability zero, or if she has already made $q^{10}$ queries chosen in step~\ref{item:eve-heavy}, she aborts.

\item\label{item:eve-heavy} If some query with $n>n_0$ is heavy at $\view_E$, she makes the lexicographically first such query $Q$.
If $Q=\mathrm{Inv}(n,k,y)$ for some $n$, $k$, and $y$, and its answer is some $x\ne\bot$, she then queries $R(n,k,x)$.
She adds these queries and their answers to $\view_E$ and returns to step~\ref{item:eve-abort}.
If no query with $n>n_0$ is heavy at $\view_E$, the learning phase ends.
\end{enumerate}
After the learning phase following the last step, she samples $\view'_A$ from a distribution whose statistical distance from $\cD^{\view_E}_A$ is at most $2^{-\secp}$, and outputs the key that Alice computes from $\view'_A$.
If she aborts, she outputs $0$.
\end{construction}

\begin{remark}
Without $\mathrm{Inv}$, Eve is essentially the eavesdropper of Barak and Mahmoody~\cite{JC:BarMah17}.
The oracle $\mathrm{Inv}$ causes the following differences.
First, a query to $\mathrm{Inv}$ can be heavy, and if it returns some $x\ne\bot$, Eve then queries $R(n,k,x)$.
Second, $\mathsf{Good}$ also requires that no collision occurs.
For small $n$, a ball $B(y)$ contains $R(n,k,x)$ for two inputs $x$ with non-negligible probability, and answers of $\mathrm{Inv}$ can depend on outputs $R(n,k,x)$ at inputs that no party has queried.
Eve therefore queries $R$ at every input with $n\le n_0$, and $\mathsf{Good}$ excludes collisions only for $n>n_0$.
\end{remark}

We next confirm that Eve can be implemented in polynomial time.
\begin{proposition}[Efficient Eve]
\label{prop:efficient-eve}
Construction~\ref{constr:eve} can be implemented by a uniform PPT algorithm that, given $1^\secp$ and the transcript, makes queries to $\cO$.
\end{proposition}
\begin{proof}[Proof of \cref{prop:efficient-eve}]
Eve first queries $R$ at all inputs with $n\le n_0$, which are $O(q^{2C})$ queries.
By step~\ref{item:eve-abort} of \cref{constr:eve}, she makes at most $q^{10}$ queries chosen in step~\ref{item:eve-heavy}.
Each step of the learning phase reduces to deciding whether $\view_E$ and $\mathsf{Good}$ have positive joint probability or comparing probabilities under $\cD^{\view_E}$.
These probabilities are ratios of sums, over candidate pairs of views of polynomial length, of explicit products of exponentially many factors.
Such comparisons are decidable exactly in polynomial space.
For the final sample, Eve encodes Alice's views as strings of a polynomial length $\ell$ and draws $\view'_A$ bit by bit.
She computes each conditional probability to $\secp+\ell$ bits, which again reduces to such comparisons.
Each bit then contributes statistical error at most $2^{-\secp-\ell}$, so the total error is at most $\ell\cdot2^{-\secp-\ell}\le2^{-\secp}$.
Since $L$ is PSPACE-complete, every step takes polynomial time with queries to $L$.
\end{proof}

Since Eve runs in polynomial time, it remains to bound her success probability on average over the oracle.

\begin{theorem}[Oracle-averaged learning attack]
\label{thm:learning-attack}
Eve outputs a bit $K_E$ satisfying
\begin{align}
&\Pr_{\cO}\bigl[K_E=K_B : (K_A,K_B,\tau)\gets\Pi^{\cO}(1^\secp),K_E\gets\mathrm{Eve}^{\cO}(1^\secp,\tau)\bigr]\notag\\
\ge{}&\Pr_{\cO}\bigl[K_A=K_B : (K_A,K_B,\tau)\gets\Pi^{\cO}(1^\secp),K_E\gets\mathrm{Eve}^{\cO}(1^\secp,\tau)\bigr]-O(q^{-3}).
\end{align}
\end{theorem}

We prove \cref{thm:learning-attack} using the following two lemmas.
The first lemma shows that Eve succeeds in learning with high probability.
\begin{lemma}[Failure probability]
\label{lem:failure}
Let $\mathrm{Fail}$ be the event that Eve aborts or that $\mathsf{Good}$ does not hold after her last learning phase.
Then $\Pr_{\cO}[\mathrm{Fail}]=O(q^{-3})$.
\end{lemma}
The second lemma shows that the views of Alice and Bob given $\view_E$ and $\mathsf{Good}$ are nearly independent at the end of each learning phase.
\begin{lemma}[Approximate independence]
\label{lem:approximate-independence}
Let $\view_E$ be a view of Eve during the attack such that $\cD^{\view_E}$ is defined and every possible query $Q$ to $R$ or $\mathrm{Inv}$ with $n>n_0$ satisfies $w(Q)<q^{-6}$.
Then
\begin{align}
\mathrm{SD}\bigl(\cD^{\view_E},\cD^{\view_E}_A\otimes\cD^{\view_E}_B\bigr)\le O(q^{-5}).
\label{eq:approximate-independence}
\end{align}
\end{lemma}

Now we prove \cref{thm:learning-attack}.

\begin{proof}[Proof of \cref{thm:learning-attack}]
Fix a final view $\view_E$ of Eve in which she does not abort, and condition on $\view_E$ and $\neg\mathrm{Fail}$.
For such a view, this is conditioning on $\view_E$ and $\mathsf{Good}$, so $(\view_A,\view_B)$ follows $\cD^{\view_E}$.
Because the last learning phase ended without aborting, every possible query $Q$ to $R$ or $\mathrm{Inv}$ with $n>n_0$ satisfies $w(Q)<q^{-6}$.
Let $\widehat{\cD}^{\view_E}_A$ be the distribution of Eve's sample $\view'_A$.
By \cref{constr:eve}, $\view'_A$ is independent of $\view_B$ and satisfies $\mathrm{SD}(\widehat{\cD}^{\view_E}_A,\cD^{\view_E}_A)\le2^{-\secp}$.
Hence $(\view'_A,\view_B)$ follows $\widehat{\cD}^{\view_E}_A\otimes\cD^{\view_E}_B$, and $K_E$ is the key computed from $\view'_A$ as Alice would.
Writing $K_A$ and $K_B$ in the subscripted probabilities for the keys computed from $\view_A$ and $\view_B$, we obtain
\begin{align}
\Pr[K_E=K_B\mid\view_E,\neg\mathrm{Fail}]
&=\Pr_{(\view_A,\view_B)\gets\widehat{\cD}^{\view_E}_A\otimes\cD^{\view_E}_B}[K_A=K_B]\notag\\
&\ge\Pr_{(\view_A,\view_B)\gets\cD^{\view_E}_A\otimes\cD^{\view_E}_B}[K_A=K_B]-2^{-\secp}\notag\\
&\ge\Pr_{(\view_A,\view_B)\gets\cD^{\view_E}}[K_A=K_B]-O(q^{-5})-2^{-\secp}\notag\\
&=\Pr[K_A=K_B\mid\view_E,\neg\mathrm{Fail}]-O(q^{-5}),
\label{eq:learning-attack:conditional}
\end{align}
where the first inequality follows from $\mathrm{SD}(\widehat{\cD}^{\view_E}_A,\cD^{\view_E}_A)\le2^{-\secp}$ with the same marginal $\cD^{\view_E}_B$, the second from \cref{lem:approximate-independence}, and the last equality from the conditioning on $\view_E$ and $\neg\mathrm{Fail}$.
Multiplying this inequality by $\Pr_{\cO}[\view_E,\neg\mathrm{Fail}]$ and summing over all such $\view_E$, we obtain
\begin{align}
&\Pr_{\cO}\bigl[K_E=K_B : (K_A,K_B,\tau)\gets\Pi^{\cO}(1^\secp),K_E\gets\mathrm{Eve}^{\cO}(1^\secp,\tau)\bigr]\notag\\
\ge{}&\Pr_{\cO}\bigl[K_E=K_B\land\neg\mathrm{Fail} : (K_A,K_B,\tau)\gets\Pi^{\cO}(1^\secp),K_E\gets\mathrm{Eve}^{\cO}(1^\secp,\tau)\bigr]\notag\\
\ge{}&\Pr_{\cO}\bigl[K_A=K_B\land\neg\mathrm{Fail} : (K_A,K_B,\tau)\gets\Pi^{\cO}(1^\secp),K_E\gets\mathrm{Eve}^{\cO}(1^\secp,\tau)\bigr]-O(q^{-5})\notag\\
\ge{}&\Pr_{\cO}\bigl[K_A=K_B : (K_A,K_B,\tau)\gets\Pi^{\cO}(1^\secp),K_E\gets\mathrm{Eve}^{\cO}(1^\secp,\tau)\bigr]\notag\\
&-\Pr_{\cO}\bigl[\mathrm{Fail} : (K_A,K_B,\tau)\gets\Pi^{\cO}(1^\secp),K_E\gets\mathrm{Eve}^{\cO}(1^\secp,\tau)\bigr]-O(q^{-5})\notag\\
\ge{}&\Pr_{\cO}\bigl[K_A=K_B : (K_A,K_B,\tau)\gets\Pi^{\cO}(1^\secp),K_E\gets\mathrm{Eve}^{\cO}(1^\secp,\tau)\bigr]-O(q^{-3}),
\end{align}
where the second inequality follows from \cref{eq:learning-attack:conditional} with the error term multiplied by $\Pr_{\cO}[\neg\mathrm{Fail}]\le1$, the third from $\Pr_{\cO}[K_A=K_B\land\neg\mathrm{Fail}]\ge\Pr_{\cO}[K_A=K_B]-\Pr_{\cO}[\mathrm{Fail}]$, and the fourth from \cref{lem:failure}, which concludes the proof.
\end{proof}

In the rest of this section, we prove \cref{lem:approximate-independence} in \cref{subsec:proxy} and \cref{lem:failure} in \cref{subsec:attack-analysis}.

\subsection{Approximate independence}
\label{subsec:proxy}

In this subsection, we prove \cref{lem:approximate-independence}.
Throughout this subsection, fix a view $\view_E$ of Eve during the attack such that $\cD^{\view_E}$ is defined.
The proof consists of two steps.
We first define a simpler distribution $\widetilde{\cD}^{\view_E}$ and show that it is close to $\cD^{\view_E}$.
We then show that $\widetilde{\cD}^{\view_E}$ is close to the product of its marginals.

\paragraph{Definition of $\widetilde{\cD}^{\view_E}$.}
To define $\widetilde{\cD}^{\view_E}$, we first write $\cD^{\view_E}$ explicitly.

\begin{lemma}
\label{lem:view-probability}
Let $(\view_A,\view_B)\in\Support(\cD^{\view_E})$.
Then
\begin{align}
\cD^{\view_E}(\view_A,\view_B)
\propto
\prod_{n>n_0,\,k\in\bit^n}2^{-10n\,r_{n,k}}\Bigl(1-|U_{n,k}|2^{-10n}\Bigr)^{2^n-r_{n,k}},
\label{eq:view-probability}
\end{align}
where, for $n>n_0$ and $k\in\bit^n$, $r_{n,k}$ is the number of $x$ such that $R(n,k,x)$ is queried in the three views, and $U_{n,k}$ is the union of $B(y)$ over all queries $\mathrm{Inv}(n,k,y)$ in the three views.
\end{lemma}
\begin{proof}[Proof of \cref{lem:view-probability}]
First we characterize the oracles that produce $(\view_A,\view_B,\view_E)$ with $\mathsf{Good}$ holding, and then multiply probabilities over the inputs of $R$.
Fix the internal randomness of Alice and Bob as in $(\view_A,\view_B)$.
This internal randomness is uniform over strings of a fixed length and independent of $R$ and $\mathrm{Inv}$.
Once the internal randomness and the answers to the queries to $R$ and $\mathrm{Inv}$ are fixed, the whole execution, including the transcript and the three views, is determined.
Moreover, the answers of $\mathrm{Inv}$ are determined by $R$.
The following claim expresses the event that an oracle produces the three views with $\mathsf{Good}$ holding as a condition on $R(n,k,x)$ for each input $(n,k,x)$.

\begin{claim}
\label{clm:view-probability-conditions}
An oracle $\cO=(R,\mathrm{Inv},L)$ produces the three views with $\mathsf{Good}$ holding if and only if the following two conditions hold.
\begin{enumerate}

\item\label{item:view-recorded} $R(n,k,x)$ equals the answer to $R(n,k,x)$ recorded in the three views, for every $(n,k,x)\in\mathrm{dom}_R(\view_A)\cup\mathrm{dom}_R(\view_B)\cup\mathrm{dom}_R(\view_E)$.

\item\label{item:view-outside} $R(n,k,x)\notin U_{n,k}$ for every $(n,k,x)\notin\mathrm{dom}_R(\view_A)\cup\mathrm{dom}_R(\view_B)\cup\mathrm{dom}_R(\view_E)$ with $n>n_0$.
\end{enumerate}
\end{claim}
We prove the claim later.
We now compute the probability that condition~\ref{item:view-recorded} and condition~\ref{item:view-outside} in \cref{clm:view-probability-conditions} hold over the choice of $R$.
The outputs $R(n,k,x)$ for distinct inputs $(n,k,x)$ are independent and uniform in $\bit^{10n}$.
Thus, for each $(n,k,x)\in\mathrm{dom}_R(\view_A)\cup\mathrm{dom}_R(\view_B)\cup\mathrm{dom}_R(\view_E)$, the output $R(n,k,x)$ equals the answer to $R(n,k,x)$ recorded in the three views with probability $2^{-10n}$.
For each $(n,k,x)\notin\mathrm{dom}_R(\view_A)\cup\mathrm{dom}_R(\view_B)\cup\mathrm{dom}_R(\view_E)$ with $n>n_0$, we have $R(n,k,x)\notin U_{n,k}$ with probability $1-|U_{n,k}|2^{-10n}$.
By independence, the probability that condition~\ref{item:view-recorded} and condition~\ref{item:view-outside} hold is the product of these probabilities.
Since Eve queries $R$ at every input with $n\le n_0$ at the beginning of \cref{constr:eve}, these inputs all lie in $\mathrm{dom}_R(\view_E)$, and this product equals
\begin{align}
\Biggl(\prod_{n\le n_0,\,k,x\in\bit^n}2^{-10n}\Biggr)\prod_{n>n_0,\,k\in\bit^n}2^{-10n\,r_{n,k}}\Bigl(1-|U_{n,k}|2^{-10n}\Bigr)^{2^n-r_{n,k}}.
\end{align}
Therefore, $\cD^{\view_E}(\view_A,\view_B)$ equals the probability of the fixed internal randomness times this product, divided by the probability of $\view_E$ and $\mathsf{Good}$.
The probability of the fixed internal randomness, the first product, and the probability of $\view_E$ and $\mathsf{Good}$ are the same for all pairs $(\view_A,\view_B)$.
Hence, we obtain
\begin{align}
\cD^{\view_E}(\view_A,\view_B)
\propto
\prod_{n>n_0,\,k\in\bit^n}2^{-10n\,r_{n,k}}\Bigl(1-|U_{n,k}|2^{-10n}\Bigr)^{2^n-r_{n,k}}.
\end{align}
\end{proof}

It remains to prove \cref{clm:view-probability-conditions}.

\begin{proof}[Proof of \cref{clm:view-probability-conditions}]
We first prove the ``if'' direction.
Suppose that condition~\ref{item:view-recorded} and condition~\ref{item:view-outside} hold.
Since the internal randomness is fixed, it suffices to show that every query in the three views returns its recorded answer under $\cO$ and that no collision occurs.
The condition $\mathrm{dom}_R(\view_A)\cap\mathrm{dom}_R(\view_B)\subseteq\mathrm{dom}_R(\view_E)$ in \cref{def:good} depends only on the three views, so it holds because $(\view_A,\view_B)\in\Support(\cD^{\view_E})$.
Since $(\view_A,\view_B)\in\Support(\cD^{\view_E})$, some oracle $\cO^*=(R^*,\mathrm{Inv}^*,L)$ produces the three views with $\mathsf{Good}$ holding.
Thus the three views actually occur under $\cO^*$, and we compare the query answers under $\cO$ with those under $\cO^*$.
By condition~\ref{item:view-recorded} and the choice of $\cO^*$, both $R(n,k,x)$ and $R^*(n,k,x)$ equal the recorded answer, so $R(n,k,x)=R^*(n,k,x)$ for every $(n,k,x)\in\mathrm{dom}_R(\view_A)\cup\mathrm{dom}_R(\view_B)\cup\mathrm{dom}_R(\view_E)$.
Moreover, $\mathrm{dom}_R(\view_A)\cup\mathrm{dom}_R(\view_B)\cup\mathrm{dom}_R(\view_E)$ contains every input $(n,k,x)$ with $n\le n_0$, because Eve queries them all at the beginning of \cref{constr:eve}.
We check each type of query.
\begin{itemize}

\item A query $R(n,k,x)$: it returns its recorded answer by condition~\ref{item:view-recorded}.

\item A query $\mathrm{Inv}(n,k,y)$ with $n\le n_0$: its answer is determined by $R(n,k,x)$ for the inputs $(n,k,x)$ with $n\le n_0$, and $R(n,k,x)=R^*(n,k,x)$ for these inputs.
Hence it has the same answer as under $\cO^*$, which is the recorded answer.

\item A query $\mathrm{Inv}(n,k,y)$ with $n>n_0$ and recorded answer $u$: under $\cO^*$, since the query returns $u$ and causes no collision, $\{x\in\bit^n:R^*(n,k,x)\in B(y)\}$ equals $\{u\}$ if $u\ne\bot$, and $\emptyset$ if $u=\bot$.
If $u\ne\bot$, the query is followed by $R(n,k,u)$ by \cref{def:normal-form} and step~\ref{item:eve-heavy} of \cref{constr:eve}, so $(n,k,u)\in\mathrm{dom}_R(\view_A)\cup\mathrm{dom}_R(\view_B)\cup\mathrm{dom}_R(\view_E)$.
For every $x\in\bit^n$ with $(n,k,x)\in\mathrm{dom}_R(\view_A)\cup\mathrm{dom}_R(\view_B)\cup\mathrm{dom}_R(\view_E)$, we have $R(n,k,x)=R^*(n,k,x)$.
For every $x\in\bit^n$ with $(n,k,x)\notin\mathrm{dom}_R(\view_A)\cup\mathrm{dom}_R(\view_B)\cup\mathrm{dom}_R(\view_E)$, condition~\ref{item:view-outside} gives $R(n,k,x)\notin B(y)$, since $n>n_0$ and $B(y)\subseteq U_{n,k}$.
Hence, under $\cO$ as well, $\{x\in\bit^n:R(n,k,x)\in B(y)\}$ equals $\{u\}$ if $u\ne\bot$, and $\emptyset$ if $u=\bot$.
Thus the query returns $u$ and causes no collision.
\end{itemize}
Therefore, $\cO$ produces the three views with $\mathsf{Good}$ holding.

We next prove the ``only if'' direction.
Suppose that $\cO$ produces the three views with $\mathsf{Good}$ holding.
Condition~\ref{item:view-recorded} holds because the three views record the answers of $R$.
For condition~\ref{item:view-outside}, suppose for contradiction that $R(n,k,x)\in U_{n,k}$ for some $(n,k,x)\notin\mathrm{dom}_R(\view_A)\cup\mathrm{dom}_R(\view_B)\cup\mathrm{dom}_R(\view_E)$ with $n>n_0$.
Then $R(n,k,x)\in B(y)$ for some query $\mathrm{Inv}(n,k,y)$ in the three views.
Under $\cO$, this query either returns $x$ or causes a collision.
If it returns $x$, it is followed by $R(n,k,x)$ by \cref{def:normal-form} and step~\ref{item:eve-heavy} of \cref{constr:eve}, so $(n,k,x)\in\mathrm{dom}_R(\view_A)\cup\mathrm{dom}_R(\view_B)\cup\mathrm{dom}_R(\view_E)$, a contradiction.
A collision contradicts $\mathsf{Good}$.
Thus condition~\ref{item:view-outside} also holds, which concludes the proof.
\end{proof}

We define $\widetilde{\cD}^{\view_E}$ by ignoring the factors $(1-|U_{n,k}|2^{-10n})^{2^n-r_{n,k}}$ in \cref{eq:view-probability}.
\begin{definition}[Proxy distribution]
\label{def:proxy-distribution}
We define $\widetilde{\cD}^{\view_E}$ as the distribution on $\Support(\cD^{\view_E})$ such that
\begin{align}
\widetilde{\cD}^{\view_E}(\view_A,\view_B)\propto\prod_{n>n_0,\,k\in\bit^n}2^{-10n\,r_{n,k}},
\end{align}
where, as in \cref{lem:view-probability}, for $n>n_0$ and $k\in\bit^n$, $r_{n,k}$ is the number of $x$ such that $R(n,k,x)$ is queried in $\view_A$, $\view_B$, or $\view_E$.
We define $\widetilde{\cD}^{\view_E}_A$ and $\widetilde{\cD}^{\view_E}_B$ as its marginals.
\end{definition}
Since the ignored factors are close to $1$, $\widetilde{\cD}^{\view_E}$ is close to $\cD^{\view_E}$.
We make this precise in the following lemma.
\begin{lemma}
\label{lem:proxy-ratio}
$\mathrm{SD}(\cD^{\view_E},\widetilde{\cD}^{\view_E})=O(q^{-100})$.
\end{lemma}
\begin{proof}[Proof of \cref{lem:proxy-ratio}]
For $(\view_A,\view_B)\in\Support(\cD^{\view_E})$, let $W(\view_A,\view_B)$ be the product of the ignored factors in \cref{eq:view-probability}:
\begin{align}
W(\view_A,\view_B)\coloneqq\prod_{n>n_0,\,k\in\bit^n}\Bigl(1-|U_{n,k}|2^{-10n}\Bigr)^{2^n-r_{n,k}},
\end{align}
where $r_{n,k}$ and $U_{n,k}$ are as in \cref{lem:view-probability}.

We first bound $W$.
Fix $(\view_A,\view_B)\in\Support(\cD^{\view_E})$.
Since $U_{n,k}\subseteq\bit^{10n}$, each factor $1-|U_{n,k}|2^{-10n}$ lies in $[0,1]$, and we have
\begin{align}
W(\view_A,\view_B)
\ge\prod_{n>n_0,\,k\in\bit^n}\Bigl(1-|U_{n,k}|2^{-10n}\Bigr)^{2^n}
\ge1-\sum_{n>n_0,\,k\in\bit^n}2^{-9n}|U_{n,k}|,
\label{eq:proxy-ratio:sum}
\end{align}
where the first inequality holds because each factor lies in $[0,1]$ and $2^n-r_{n,k}\le2^n$, and the second applies $\prod_i(1-a_i)\ge1-\sum_ia_i$ for $a_i\in[0,1]$ to the product in which each factor $1-|U_{n,k}|2^{-10n}$ appears $2^n$ times, together with $2^n\cdot2^{-10n}=2^{-9n}$.

Since $U_{n,k}$ is the union of $B(y)$ over all queries $\mathrm{Inv}(n,k,y)$ in the three views, the sum in \cref{eq:proxy-ratio:sum} is at most the sum of $2^{-9n}|B(y)|$ over all queries $\mathrm{Inv}(n,k,y)$ with $n>n_0$ in the three views.
It therefore suffices to bound the number of these queries and each term $2^{-9n}|B(y)|$.
Eve queries $\mathrm{Inv}$ only in step~\ref{item:eve-heavy} of \cref{constr:eve}, so she makes at most $q^{10}$ such queries.
Together with at most $q$ queries by each of Alice and Bob, there are at most $2q^{10}$ queries to $\mathrm{Inv}$ with $n>n_0$ in the three views.
For each such query $\mathrm{Inv}(n,k,y)$, \cref{lem:hamming-ball} gives $|B(y)|\le2^{10h_2(\delta)n}$.
Since $\delta<1/4$, we have $h_2(\delta)<h_2(1/4)<17/20$.
Combined with $n>n_0\ge240\log_2q$, this gives
\begin{align}
2^{-9n}|B(y)|\le2^{-9n+10h_2(\delta)n}\le2^{-n/2}\le q^{-120},
\label{eq:proxy-ratio:ball}
\end{align}
which bounds the term $2^{-9n}|B(y)|$ of each query.
By \cref{eq:proxy-ratio:sum,eq:proxy-ratio:ball} and the bound of $2q^{10}$ on the number of queries, we obtain
\begin{align}
1\ge W(\view_A,\view_B)\ge1-2q^{10}q^{-120}=1-2q^{-110}.
\label{eq:proxy-ratio:W}
\end{align}

We next relate $\cD^{\view_E}$ and $\widetilde{\cD}^{\view_E}$ via $W$.
By \cref{lem:view-probability}, there is a constant $c>0$ that does not depend on $(\view_A,\view_B)$ such that
\begin{align}
\cD^{\view_E}(\view_A,\view_B)
=c\,W(\view_A,\view_B)\prod_{n>n_0,\,k\in\bit^n}2^{-10n\,r_{n,k}}
\end{align}
for every $(\view_A,\view_B)\in\Support(\cD^{\view_E})$.
Similarly, by \cref{def:proxy-distribution}, there is a constant $\tilde{c}>0$ that does not depend on $(\view_A,\view_B)$ such that
\begin{align}
\widetilde{\cD}^{\view_E}(\view_A,\view_B)
=\tilde{c}\prod_{n>n_0,\,k\in\bit^n}2^{-10n\,r_{n,k}}
\end{align}
for every $(\view_A,\view_B)\in\Support(\cD^{\view_E})$.
Substituting the second equation into the first, we obtain
\begin{align}
\cD^{\view_E}(\view_A,\view_B)
=\frac{c}{\tilde{c}}\,W(\view_A,\view_B)\,\widetilde{\cD}^{\view_E}(\view_A,\view_B)
\label{eq:proxy-ratio:prop}
\end{align}
for every $(\view_A,\view_B)\in\Support(\cD^{\view_E})$.
Summing \cref{eq:proxy-ratio:prop} over $(\view'_A,\view'_B)\in\Support(\cD^{\view_E})$ and using that $\cD^{\view_E}$ and $\widetilde{\cD}^{\view_E}$ are distributions on $\Support(\cD^{\view_E})$, we obtain
\begin{align}
1
&=\sum_{(\view'_A,\view'_B)\in\Support(\cD^{\view_E})}\cD^{\view_E}(\view'_A,\view'_B)\notag\\
&=\frac{c}{\tilde{c}}\sum_{(\view'_A,\view'_B)\in\Support(\cD^{\view_E})}W(\view'_A,\view'_B)\,\widetilde{\cD}^{\view_E}(\view'_A,\view'_B)\notag\\
&=\frac{c}{\tilde{c}}\,\Exp_{(\view'_A,\view'_B)\gets\widetilde{\cD}^{\view_E}}[W(\view'_A,\view'_B)].
\end{align}
Hence $c/\tilde{c}=1/\Exp_{(\view'_A,\view'_B)\gets\widetilde{\cD}^{\view_E}}[W(\view'_A,\view'_B)]$, and substituting this into \cref{eq:proxy-ratio:prop} gives, for every $(\view_A,\view_B)\in\Support(\cD^{\view_E})$,
\begin{align}
\cD^{\view_E}(\view_A,\view_B)=\frac{W(\view_A,\view_B)}{\Exp_{(\view'_A,\view'_B)\gets\widetilde{\cD}^{\view_E}}[W(\view'_A,\view'_B)]}\,\widetilde{\cD}^{\view_E}(\view_A,\view_B).
\end{align}
By \cref{eq:proxy-ratio:W}, the numerator is at least $1-2q^{-110}$ and the denominator is at most $1$.
Hence $\cD^{\view_E}(\view_A,\view_B)\ge(1-2q^{-110})\widetilde{\cD}^{\view_E}(\view_A,\view_B)$ for every $(\view_A,\view_B)\in\Support(\cD^{\view_E})$.
Outside $\Support(\cD^{\view_E})$, both $\cD^{\view_E}$ and $\widetilde{\cD}^{\view_E}$ are $0$, since they have the same support.
Thus, for every $(\view_A,\view_B)$, we have
\begin{align}
\widetilde{\cD}^{\view_E}(\view_A,\view_B)-\cD^{\view_E}(\view_A,\view_B)\le2q^{-110}\,\widetilde{\cD}^{\view_E}(\view_A,\view_B).
\end{align}
Therefore,
\begin{align}
\mathrm{SD}\bigl(\cD^{\view_E},\widetilde{\cD}^{\view_E}\bigr)
&=\sum_{(\view_A,\view_B)}\max\Bigl\{\widetilde{\cD}^{\view_E}(\view_A,\view_B)-\cD^{\view_E}(\view_A,\view_B),\,0\Bigr\}\notag\\
&\le\sum_{(\view_A,\view_B)}2q^{-110}\,\widetilde{\cD}^{\view_E}(\view_A,\view_B)\notag\\
&=2q^{-110}=O(q^{-100}),
\end{align}
which concludes the proof.
\end{proof}

\paragraph{Approximate independence of $\widetilde{\cD}^{\view_E}$.}
Our next goal is to show that $\widetilde{\cD}^{\view_E}$ is close to the product of its marginals, as stated in the following lemma.
\begin{lemma}
\label{lem:proxy-independence}
Suppose that every possible query $Q$ to $R$ or $\mathrm{Inv}$ with $n>n_0$ satisfies $w(Q)<q^{-6}$.
Then
\begin{align}
\mathrm{SD}\bigl(\widetilde{\cD}^{\view_E},\widetilde{\cD}^{\view_E}_A\otimes\widetilde{\cD}^{\view_E}_B\bigr)=O(q^{-5}).
\end{align}
\end{lemma}

To prove \cref{lem:proxy-independence}, we first write $\widetilde{\cD}^{\view_E}$ on its support as the product of a term depending only on $\view_A$ and a term depending only on $\view_B$.
For $\view_A\in\Support(\widetilde{\cD}^{\view_E}_A)$, define
\begin{align}
\alpha(\view_A)\coloneqq\prod_{\substack{(n,k,x)\in\mathrm{dom}_R(\view_A)\setminus\mathrm{dom}_R(\view_E)\\n>n_0}}2^{-10n},
\end{align}
and set $\alpha(\view_A)\coloneqq0$ otherwise.
Define $\beta$ analogously with $\Support(\widetilde{\cD}^{\view_E}_B)$.
\begin{lemma}
\label{lem:product-form}
We have
\begin{align}
\widetilde{\cD}^{\view_E}(\view_A,\view_B)\propto\alpha(\view_A)\beta(\view_B)\mathbf 1_{\Support(\widetilde{\cD}^{\view_E})}(\view_A,\view_B),
\end{align}
where $\mathbf 1_{\Support(\widetilde{\cD}^{\view_E})}(\view_A,\view_B)$ is $1$ if $(\view_A,\view_B)\in\Support(\widetilde{\cD}^{\view_E})$ and $0$ otherwise.
\end{lemma}
\begin{proof}[Proof of \cref{lem:product-form}]
We factor the product defining $\widetilde{\cD}^{\view_E}$ on its support into terms depending on $\view_E$, $\view_A$, and $\view_B$.
Fix $(\view_A,\view_B)\in\Support(\widetilde{\cD}^{\view_E})$.
Since $\mathsf{Good}$ holds on $\Support(\widetilde{\cD}^{\view_E})=\Support(\cD^{\view_E})$, we have $\mathrm{dom}_R(\view_A)\cap\mathrm{dom}_R(\view_B)\subseteq\mathrm{dom}_R(\view_E)$.
Thus the sets $\mathrm{dom}_R(\view_E)$, $\mathrm{dom}_R(\view_A)\setminus\mathrm{dom}_R(\view_E)$, and $\mathrm{dom}_R(\view_B)\setminus\mathrm{dom}_R(\view_E)$ are pairwise disjoint.
Moreover, $\view_A\in\Support(\widetilde{\cD}^{\view_E}_A)$ and $\view_B\in\Support(\widetilde{\cD}^{\view_E}_B)$.
Hence the remaining product in \cref{eq:view-probability} (used in \cref{def:proxy-distribution}) factors as
\begin{align}
\prod_{n>n_0,\,k\in\bit^n}2^{-10n\,r_{n,k}}
=\Biggl(\prod_{\substack{(n,k,x)\in\mathrm{dom}_R(\view_E)\\n>n_0}}2^{-10n}\Biggr)\alpha(\view_A)\beta(\view_B).
\end{align}
The first factor on the right-hand side depends only on $\view_E$, so \cref{def:proxy-distribution} gives the proportionality on $\Support(\widetilde{\cD}^{\view_E})$.
Outside $\Support(\widetilde{\cD}^{\view_E})$, both sides are $0$.
\end{proof}

By \cref{lem:product-form}, $\widetilde{\cD}^{\view_E}$ differs from a product distribution only through the indicator of $\Support(\widetilde{\cD}^{\view_E})$.
Hence, its statistical distance from $\widetilde{\cD}^{\view_E}_A\otimes\widetilde{\cD}^{\view_E}_B$ is at most twice the probability that a pair drawn from $\widetilde{\cD}^{\view_E}_A\otimes\widetilde{\cD}^{\view_E}_B$ lies outside $\Support(\widetilde{\cD}^{\view_E})$, as shown in the following lemma.
\begin{lemma}
\label{lem:exchange}
We have
\begin{align}
\mathrm{SD}\bigl(\widetilde{\cD}^{\view_E},\widetilde{\cD}^{\view_E}_A\otimes\widetilde{\cD}^{\view_E}_B\bigr)\le2\Pr_{(\view_A,\view_B)\gets\widetilde{\cD}^{\view_E}_A\otimes\widetilde{\cD}^{\view_E}_B}\bigl[(\view_A,\view_B)\notin\Support(\widetilde{\cD}^{\view_E})\bigr].
\end{align}
\end{lemma}
\begin{proof}[Proof of \cref{lem:exchange}]
Let
\begin{align}
\Delta\coloneqq\Pr_{(\view_A,\view_B)\gets\widetilde{\cD}^{\view_E}_A\otimes\widetilde{\cD}^{\view_E}_B}\bigl[(\view_A,\view_B)\notin\Support(\widetilde{\cD}^{\view_E})\bigr].
\end{align}
We compare $\widetilde{\cD}^{\view_E}\otimes\widetilde{\cD}^{\view_E}$ with the distribution obtained by exchanging the views of Bob between two independent samples from $\widetilde{\cD}^{\view_E}$, and then project to the first two coordinates.
Let $\cP$ be the distribution of $(\view_A,\view'_B,\view'_A,\view_B)$ for $(\view_A,\view_B)$ and $(\view'_A,\view'_B)$ drawn independently from $\widetilde{\cD}^{\view_E}$; that is, for every 4-tuple $(v_A,v_B,v'_A,v'_B)$,
\begin{align}
\cP(v_A,v_B,v'_A,v'_B)=\widetilde{\cD}^{\view_E}(v_A,v'_B)\,\widetilde{\cD}^{\view_E}(v'_A,v_B),
\end{align}
while $(\widetilde{\cD}^{\view_E}\otimes\widetilde{\cD}^{\view_E})(v_A,v_B,v'_A,v'_B)=\widetilde{\cD}^{\view_E}(v_A,v_B)\,\widetilde{\cD}^{\view_E}(v'_A,v'_B)$.
By \cref{lem:product-form}, if the four pairs $(v_A,v_B)$, $(v'_A,v'_B)$, $(v_A,v'_B)$, and $(v'_A,v_B)$ all lie in $\Support(\widetilde{\cD}^{\view_E})$, then
\begin{align}
\widetilde{\cD}^{\view_E}(v_A,v_B)\,\widetilde{\cD}^{\view_E}(v'_A,v'_B)=\widetilde{\cD}^{\view_E}(v_A,v'_B)\,\widetilde{\cD}^{\view_E}(v'_A,v_B),
\label{eq:exchange:equal}
\end{align}
since both sides are proportional to $\alpha(v_A)\beta(v_B)\alpha(v'_A)\beta(v'_B)$ with the same constant.

We now bound $\mathrm{SD}(\widetilde{\cD}^{\view_E}\otimes\widetilde{\cD}^{\view_E},\cP)$.
Suppose that a 4-tuple $(v_A,v_B,v'_A,v'_B)$ satisfies
\begin{align}
(\widetilde{\cD}^{\view_E}\otimes\widetilde{\cD}^{\view_E})(v_A,v_B,v'_A,v'_B)>\cP(v_A,v_B,v'_A,v'_B).
\end{align}
Then the left-hand side is positive, so both $(v_A,v_B)$ and $(v'_A,v'_B)$ lie in $\Support(\widetilde{\cD}^{\view_E})$.
By \cref{eq:exchange:equal}, at least one of $(v_A,v'_B)$ and $(v'_A,v_B)$ must then lie outside $\Support(\widetilde{\cD}^{\view_E})$.
Hence,
\begin{align}
&\mathrm{SD}\bigl(\widetilde{\cD}^{\view_E}\otimes\widetilde{\cD}^{\view_E},\cP\bigr)
\notag\\
=&\sum_{\substack{v=(v_A,v_B,v'_A,v'_B):\\(\widetilde{\cD}^{\view_E}\otimes\widetilde{\cD}^{\view_E})(v)>\cP(v)}}
\bigl((\widetilde{\cD}^{\view_E}\otimes\widetilde{\cD}^{\view_E})(v)-\cP(v)\bigr)\notag\\
\le&\Pr_{\substack{(\view_A,\view_B)\gets\widetilde{\cD}^{\view_E}\\(\view'_A,\view'_B)\gets\widetilde{\cD}^{\view_E}}}
\bigl[(\view_A,\view'_B)\notin\Support(\widetilde{\cD}^{\view_E})\text{ or }(\view'_A,\view_B)\notin\Support(\widetilde{\cD}^{\view_E})\bigr]\notag\\
\le&2\Delta,
\end{align}
where the equality holds by the definition of statistical distance, the first inequality holds because $\cP(v)\ge0$ and every 4-tuple $v=(v_A,v_B,v'_A,v'_B)$ in the sum satisfies $(v_A,v'_B)\notin\Support(\widetilde{\cD}^{\view_E})$ or $(v'_A,v_B)\notin\Support(\widetilde{\cD}^{\view_E})$, and the second inequality follows from the union bound since $(\view_A,\view'_B)$ and $(\view'_A,\view_B)$ each have distribution $\widetilde{\cD}^{\view_E}_A\otimes\widetilde{\cD}^{\view_E}_B$.

Finally, the first two coordinates have distribution $\widetilde{\cD}^{\view_E}$ under $\widetilde{\cD}^{\view_E}\otimes\widetilde{\cD}^{\view_E}$ and distribution $\widetilde{\cD}^{\view_E}_A\otimes\widetilde{\cD}^{\view_E}_B$ under $\cP$.
Since projection does not increase statistical distance, we obtain
\begin{align}
\mathrm{SD}\bigl(\widetilde{\cD}^{\view_E},\widetilde{\cD}^{\view_E}_A\otimes\widetilde{\cD}^{\view_E}_B\bigr)\le\mathrm{SD}\bigl(\widetilde{\cD}^{\view_E}\otimes\widetilde{\cD}^{\view_E},\cP\bigr)\le2\Delta,
\end{align}
which concludes the proof.
\end{proof}

To prove \cref{lem:proxy-independence}, it suffices to show that the probability on the right-hand side of \cref{lem:exchange} is small, as stated in the following lemma.
\begin{lemma}
\label{lem:outside-support}
Suppose that every possible query $Q$ to $R$ or $\mathrm{Inv}$ with $n>n_0$ satisfies $w(Q)<q^{-6}$.
Then
\begin{align}
\Pr_{(\view_A,\view_B)\gets\widetilde{\cD}^{\view_E}_A\otimes\widetilde{\cD}^{\view_E}_B}\bigl[(\view_A,\view_B)\notin\Support(\widetilde{\cD}^{\view_E})\bigr]=O(q^{-5}).
\end{align}
\end{lemma}

\begin{proof}[Proof of \cref{lem:outside-support}]
A pair $(\view_A,\view_B)$ drawn from $\widetilde{\cD}^{\view_E}_A\otimes\widetilde{\cD}^{\view_E}_B$ lies outside $\Support(\widetilde{\cD}^{\view_E})$ only if some query in one view is a query to $R$ at an input that the other party queried and Eve did not, or a query to $\mathrm{Inv}$ whose ball contains the answer to such an input.
We bound the probability of this event using the assumption that no query $Q$ with $n>n_0$ is heavy, that is, $w(Q)<q^{-6}$.
We make this necessary condition precise in the following claim.
\begin{claim}
\label{clm:cross-queries}
If $\view_A\in\Support(\widetilde{\cD}^{\view_E}_A)$, $\view_B\in\Support(\widetilde{\cD}^{\view_E}_B)$, and $(\view_A,\view_B)\notin\Support(\widetilde{\cD}^{\view_E})$, then one of the following conditions holds.
\begin{enumerate}

\item\label{item:cross-a} Some query $Q$ in $\view_A$ satisfies $Q=R(n,k,x)$, or $Q=\mathrm{Inv}(n,k,y)$ with $R(n,k,x)\in B(y)$, for some $(n,k,x)\in\mathrm{dom}_R(\view_B)\setminus\mathrm{dom}_R(\view_E)$.

\item\label{item:cross-b} Some query $Q$ in $\view_B$ satisfies $Q=R(n,k,x)$, or $Q=\mathrm{Inv}(n,k,y)$ with $R(n,k,x)\in B(y)$, for some $(n,k,x)\in\mathrm{dom}_R(\view_A)\setminus\mathrm{dom}_R(\view_E)$.
\end{enumerate}
\end{claim}
We prove the claim later.
By \cref{clm:cross-queries} and the union bound,
\begin{align}
&\Pr_{(\view_A,\view_B)\gets\widetilde{\cD}^{\view_E}_A\otimes\widetilde{\cD}^{\view_E}_B}\bigl[(\view_A,\view_B)\notin\Support(\widetilde{\cD}^{\view_E})\bigr]\notag\\
\le{}&\Pr\bigl[\text{Condition~\ref{item:cross-a} of \cref{clm:cross-queries} holds}\bigr]
+\Pr\bigl[\text{Condition~\ref{item:cross-b} of \cref{clm:cross-queries} holds}\bigr].
\label{eq:outside-support:split}
\end{align}

We bound the first term.
The second is bounded in the same way with the roles of Alice and Bob exchanged.
Since $\view_A$ and $\view_B$ are independent, fix $\view_A\in\Support(\widetilde{\cD}^{\view_E}_A)$ and draw only $\view_B$ from $\widetilde{\cD}^{\view_E}_B$.
Because Eve has queried $R$ at every input with $n\le n_0$, we can consider only queries in $\view_A$ with $n>n_0$.
Fix a query $Q$ in $\view_A$ with $n>n_0$.
Then we have
\begin{align}
&\Pr_{\view_B\gets\widetilde{\cD}^{\view_E}_B}\bigl[\text{$Q=R(n,k,x)$, or $Q=\mathrm{Inv}(n,k,y)$ with $R(n,k,x)\in B(y)$,}\notag\\
&\qquad\text{for some $(n,k,x)\in\mathrm{dom}_R(\view_B)\setminus\mathrm{dom}_R(\view_E)$}\bigr]\notag\\
\le{}&\Pr_{(\view'_A,\view'_B)\gets\widetilde{\cD}^{\view_E}}\bigl[\text{$Q=R(n,k,x)$, or $Q=\mathrm{Inv}(n,k,y)$ with $R(n,k,x)\in B(y)$,}\notag\\
&\qquad\text{for some $(n,k,x)\in(\mathrm{dom}_R(\view'_A)\cup\mathrm{dom}_R(\view'_B))\setminus\mathrm{dom}_R(\view_E)$}\bigr]\notag\\
\le{}&w(Q)+O(q^{-100})=O(q^{-6}),
\label{eq:outside-support:weight}
\end{align}
where the first inequality holds because $\widetilde{\cD}^{\view_E}_B$ is the marginal of $\widetilde{\cD}^{\view_E}$ on Bob's view, the second holds by \cref{eq:query-weight} and \cref{lem:proxy-ratio}, and the equality holds by the assumption that $w(Q)<q^{-6}$.
By the union bound over the at most $2q$ queries in $\view_A$ with $n>n_0$, condition~\ref{item:cross-a} of \cref{clm:cross-queries} holds with probability at most $2q\cdot O(q^{-6})=O(q^{-5})$ for every fixed $\view_A$.
Averaging over $\view_A$, the first term on the right-hand side of \cref{eq:outside-support:split} is $O(q^{-5})$.
The same holds for the second term, so the left-hand side of \cref{eq:outside-support:split} is $O(q^{-5})$.
\end{proof}

It remains to prove \cref{clm:cross-queries}.
\begin{proof}[Proof of \cref{clm:cross-queries}]
We prove the contrapositive.
Let $\view_A\in\Support(\widetilde{\cD}^{\view_E}_A)$ and $\view_B\in\Support(\widetilde{\cD}^{\view_E}_B)$, and suppose that neither condition~\ref{item:cross-a} nor condition~\ref{item:cross-b} holds.
We show that $(\view_A,\view_B)\in\Support(\widetilde{\cD}^{\view_E})$ by constructing a single oracle under which the execution produces $\view_A$, $\view_B$, and $\view_E$ with $\mathsf{Good}$ holding.

Since $\view_A\in\Support(\widetilde{\cD}^{\view_E}_A)=\Support(\cD^{\view_E}_A)$, there exist an oracle $\cO_1=(R_1,\mathrm{Inv}_1,L)$ and a view $\view'_B$ realizing $\view_A$ and $\view_E$.
That is, with the internal randomness in $\view_A$ and $\view'_B$, the execution under $\cO_1$ produces $\view_A$, $\view'_B$, and $\view_E$ with $\mathsf{Good}$ holding.
Similarly, since $\view_B\in\Support(\widetilde{\cD}^{\view_E}_B)=\Support(\cD^{\view_E}_B)$, there exist an oracle $\cO_2=(R_2,\mathrm{Inv}_2,L)$ and a view $\view'_A$ realizing $\view_B$ and $\view_E$.
That is, with the internal randomness in $\view'_A$ and $\view_B$, the execution under $\cO_2$ produces $\view'_A$, $\view_B$, and $\view_E$ with $\mathsf{Good}$ holding.
For every $(n,k,x)\in\mathrm{dom}_R(\view_E)$, both $R_1(n,k,x)$ and $R_2(n,k,x)$ equal the answer to $R(n,k,x)$ recorded in $\view_E$, and $\mathrm{dom}_R(\view_E)$ contains every input with $n\le n_0$.

We first establish the domain inclusion $\mathrm{dom}_R(\view_A)\cap\mathrm{dom}_R(\view_B)\subseteq\mathrm{dom}_R(\view_E)$.
Suppose for contradiction that some $(n,k,x)\in\mathrm{dom}_R(\view_A)\cap\mathrm{dom}_R(\view_B)$ lies outside $\mathrm{dom}_R(\view_E)$.
Then the query $Q=R(n,k,x)$ in $\view_A$ satisfies $(n,k,x)\in\mathrm{dom}_R(\view_B)\setminus\mathrm{dom}_R(\view_E)$, so condition~\ref{item:cross-a} holds, contradicting our assumption.
Hence $\mathrm{dom}_R(\view_A)\cap\mathrm{dom}_R(\view_B)\subseteq\mathrm{dom}_R(\view_E)$.

We next construct a glued oracle $\cO=(R,\mathrm{Inv},L)$.
For $n>n_0$ and $k\in\bit^n$, let $U_{n,k}$ be the union of $B(y)$ over all queries $\mathrm{Inv}(n,k,y)$ in $\view_A$, $\view_B$, and $\view_E$.
By \cref{lem:hamming-ball}, $U_{n,k}$ is the union of at most $2q^{10}$ balls of size at most $2^{10h_2(\delta)n}$, so there exists a string $z_{n,k}\in\bit^{10n}\setminus U_{n,k}$.
Every input with $n\le n_0$ lies in $\mathrm{dom}_R(\view_E)$, and the sets $\mathrm{dom}_R(\view_A)\cup\mathrm{dom}_R(\view_E)$ and $\mathrm{dom}_R(\view_B)\setminus\mathrm{dom}_R(\view_E)$ are disjoint.
We define
\begin{align}
R(n,k,x)\coloneqq
\begin{cases}
R_1(n,k,x) & \text{if }(n,k,x)\in\mathrm{dom}_R(\view_A)\cup\mathrm{dom}_R(\view_E),\\
R_2(n,k,x) & \text{if }(n,k,x)\in\mathrm{dom}_R(\view_B)\setminus\mathrm{dom}_R(\view_E),\\
z_{n,k} & \text{otherwise}.
\end{cases}
\end{align}

We show that the execution under $\cO$ with the internal randomness in $\view_A$ and $\view_B$ produces $\view_A$, $\view_B$, and $\view_E$ with $\mathsf{Good}$ holding.
Since we already have $\mathrm{dom}_R(\view_A)\cap\mathrm{dom}_R(\view_B)\subseteq\mathrm{dom}_R(\view_E)$, it suffices to verify that every query in the three views has the same answer under $\cO$ and causes no collision.
Since $R_1(n,k,x)=R_2(n,k,x)$ for every $(n,k,x)\in\mathrm{dom}_R(\view_E)$, the definition of $R$ gives $R(n,k,x)=R_1(n,k,x)$ for every $(n,k,x)\in\mathrm{dom}_R(\view_A)\cup\mathrm{dom}_R(\view_E)$ and $R(n,k,x)=R_2(n,k,x)$ for every $(n,k,x)\in\mathrm{dom}_R(\view_B)\cup\mathrm{dom}_R(\view_E)$.
Hence every query to $R$ in the three views has the same answer under $\cO$, and so does every query with $n\le n_0$, since every input with $n\le n_0$ lies in $\mathrm{dom}_R(\view_E)$.

It remains to consider a query $\mathrm{Inv}(n,k,y)$ with $n>n_0$ and answer $u$ in the three views.
Its answer under $\cO$ and whether it causes a collision depend only on $P\coloneqq\{x\in\bit^n:R(n,k,x)\in B(y)\}$, so it suffices to show that $P$ is empty if $u=\bot$ and $P=\{u\}$ otherwise.
No $x\in P$ has $(n,k,x)$ outside $\mathrm{dom}_R(\view_A)\cup\mathrm{dom}_R(\view_B)\cup\mathrm{dom}_R(\view_E)$, since there $R(n,k,x)=z_{n,k}\notin U_{n,k}\supseteq B(y)$.
Suppose that the query is Alice's or Eve's, and let $P_1\coloneqq\{x\in\bit^n:R_1(n,k,x)\in B(y)\}$.
Since $\mathsf{Good}$ holds under $\cO_1$, $P_1$ is empty if $u=\bot$ and equals $\{u\}$ otherwise.
If $u\ne\bot$, then $(n,k,u)\in\mathrm{dom}_R(\view_A)\cup\mathrm{dom}_R(\view_E)$, because Alice (by \cref{def:normal-form}) or Eve (in step~\ref{item:eve-heavy} of \cref{constr:eve}) queries $R(n,k,u)$ right after $\mathrm{Inv}(n,k,y)$.
Since $R(n,k,x)=R_1(n,k,x)$ for every $(n,k,x)\in\mathrm{dom}_R(\view_A)\cup\mathrm{dom}_R(\view_E)$, an input $(n,k,x)$ in this set satisfies $x\in P$ if and only if $x\in P_1$.

The remaining inputs are those in $\mathrm{dom}_R(\view_B)\setminus\mathrm{dom}_R(\view_E)$.
They lie outside $\mathrm{dom}_R(\view_A)\cup\mathrm{dom}_R(\view_E)$, but $R$ takes the answers of $R_2$ on them, which may lie in $B(y)$ even though those of $R_1$ do not.
Thus it remains to show that no $x\in P$ has $(n,k,x)\in\mathrm{dom}_R(\view_B)\setminus\mathrm{dom}_R(\view_E)$.
For Alice's query, if such an $x$ exists, then $R(n,k,x)=R_2(n,k,x)$ is the answer recorded in $\view_B$, so $Q=\mathrm{Inv}(n,k,y)$ in $\view_A$ satisfies $R(n,k,x)\in B(y)$ for $(n,k,x)\in\mathrm{dom}_R(\view_B)\setminus\mathrm{dom}_R(\view_E)$.
Thus condition~\ref{item:cross-a} holds, contradicting our assumption.
For Eve's query, let $P_2\coloneqq\{x\in\bit^n:R_2(n,k,x)\in B(y)\}$.
Since $\mathsf{Good}$ holds under $\cO_2$ and Eve queries $R(n,k,u)$ in step~\ref{item:eve-heavy} of \cref{constr:eve} when $u\ne\bot$, the set $P_2$ is empty or equals $\{u\}$ with $(n,k,u)\in\mathrm{dom}_R(\view_E)$.
Since $R(n,k,x)=R_2(n,k,x)$ for $(n,k,x)\in\mathrm{dom}_R(\view_B)$, such an $x$ would lie in $P_2$, contradicting $(n,k,x)\notin\mathrm{dom}_R(\view_E)$.
Hence $P=P_1$, so the query has answer $u$ and causes no collision.
Bob's queries to $\mathrm{Inv}$ with $n>n_0$ are handled in the same way with the roles of $\cO_1$, $R_1$, $\view_A$, and condition~\ref{item:cross-a} exchanged with those of $\cO_2$, $R_2$, $\view_B$, and condition~\ref{item:cross-b}.

Finally, the execution depends only on $R(n,k,x)$ for the inputs $(n,k,x)$ whose $n$ is at most the largest $n$ queried in the three views.
Because a uniformly random oracle has the same outputs as $R$ at these finitely many inputs with positive probability, we conclude that $(\view_A,\view_B)\in\Support(\cD^{\view_E})=\Support(\widetilde{\cD}^{\view_E})$.
\end{proof}

Now we are ready to prove \cref{lem:proxy-independence}.

\begin{proof}[Proof of \cref{lem:proxy-independence}]
By \cref{lem:exchange,lem:outside-support}, we have $\mathrm{SD}(\widetilde{\cD}^{\view_E},\widetilde{\cD}^{\view_E}_A\otimes\widetilde{\cD}^{\view_E}_B)\le2\cdot O(q^{-5})=O(q^{-5})$, which concludes the proof.
\end{proof}

\paragraph{Putting everything together.}
Now we are ready to prove \cref{lem:approximate-independence}.

\begin{proof}[Proof of \cref{lem:approximate-independence}]
For the hybrid argument, we define the following hybrid distributions.
\begin{itemize}

\item $\hybi{0}$: This is the same distribution as $\cD^{\view_E}$.

\item $\hybi{1}$: This is the same distribution as $\widetilde{\cD}^{\view_E}$.

\item $\hybi{2}$: This is the same distribution as $\widetilde{\cD}^{\view_E}_A\otimes\widetilde{\cD}^{\view_E}_B$.

\item $\hybi{3}$: This is the same distribution as $\cD^{\view_E}_A\otimes\cD^{\view_E}_B$.
\end{itemize}
Our goal is to show $\mathrm{SD}(\hybi{0},\hybi{3})=O(q^{-5})$.
We compare adjacent hybrids as follows.
\begin{itemize}

\item $\hybi{0}$ and $\hybi{1}$: The difference between them lies in whether the distribution is $\cD^{\view_E}$ or $\widetilde{\cD}^{\view_E}$.
Thus, by \cref{lem:proxy-ratio}, we have
\begin{align}
\mathrm{SD}(\hybi{0},\hybi{1})=O(q^{-100}).
\label{eq:approx-indep:hyb0-hyb1}
\end{align}

\item $\hybi{1}$ and $\hybi{2}$: The difference between them lies in whether the distribution is $\widetilde{\cD}^{\view_E}$ or the product of its marginals.
Since every possible query $Q$ to $R$ or $\mathrm{Inv}$ with $n>n_0$ satisfies $w(Q)<q^{-6}$, by \cref{lem:proxy-independence}, we have
\begin{align}
\mathrm{SD}(\hybi{1},\hybi{2})=O(q^{-5}).
\label{eq:approx-indep:hyb1-hyb2}
\end{align}

\item $\hybi{2}$ and $\hybi{3}$: The difference between them lies in whether the product is of the marginals of $\widetilde{\cD}^{\view_E}$ or of $\cD^{\view_E}$.
Since the statistical distance between marginals is at most that between the joint distributions, \cref{lem:proxy-ratio} gives
\begin{align}
\mathrm{SD}(\hybi{2},\hybi{3})\le\mathrm{SD}\bigl(\widetilde{\cD}^{\view_E}_A,\cD^{\view_E}_A\bigr)+\mathrm{SD}\bigl(\widetilde{\cD}^{\view_E}_B,\cD^{\view_E}_B\bigr)=O(q^{-100}).
\label{eq:approx-indep:hyb2-hyb3}
\end{align}
\end{itemize}
From \cref{eq:approx-indep:hyb0-hyb1,eq:approx-indep:hyb1-hyb2,eq:approx-indep:hyb2-hyb3} and the triangle inequality, we obtain $\mathrm{SD}(\hybi{0},\hybi{3})=O(q^{-5})$, which concludes the proof.
\end{proof}

\subsection{Bounding the failure probability}
\label{subsec:attack-analysis}

In this subsection, we prove \cref{lem:failure}.
We decompose $\mathrm{Fail}$ into the following two events.
\begin{itemize}

\item $\mathrm{Miss}$: $\mathsf{Good}$ fails before Eve has made $q^{10}$ queries chosen in step~\ref{item:eve-heavy} of \cref{constr:eve}.

\item $\mathrm{Budget}$: Eve makes $q^{10}$ queries chosen in step~\ref{item:eve-heavy} of \cref{constr:eve}, and $\mathsf{Good}$ holds immediately before each of them.
\end{itemize}
The following lemma shows that it suffices to bound the probability of each of these events.
\begin{lemma}
\label{lem:failure-decomposition}
$\mathrm{Fail}\subseteq\mathrm{Miss}\cup\mathrm{Budget}$.
\end{lemma}
\begin{proof}[Proof of \cref{lem:failure-decomposition}]
Suppose that neither $\mathrm{Miss}$ nor $\mathrm{Budget}$ occurs.
Since $\mathrm{Miss}$ does not occur, $\mathsf{Good}$ holds until Eve makes $q^{10}$ queries chosen in step~\ref{item:eve-heavy} of \cref{constr:eve}, if she ever does.
Since $\mathrm{Budget}$ does not occur, she makes fewer than $q^{10}$ such queries.
Hence, $\mathsf{Good}$ holds throughout the execution.
The actual views therefore witness that $\view_E$ and $\mathsf{Good}$ have positive joint probability, so Eve does not abort.
Thus, $\mathrm{Fail}$ does not occur.
\end{proof}

We first bound the probability of $\mathrm{Miss}$.
$\mathsf{Good}$ fails either because a collision occurs or because its second condition fails.
The following lemma shows that collisions are unlikely, since the outputs of $R$ with $n>n_0$ are long uniform strings.
\begin{lemma}
\label{lem:coll}
Let $\mathrm{Coll}$ be the event that a collision occurs.
Then $\Pr_{\cO}[\mathrm{Coll}]=O(q^{-100})$.
\end{lemma}
\begin{proof}[Proof of \cref{lem:coll}]
Let $\gamma\coloneqq120/C$, so that $2^{-\gamma n}\le q^{-120}$ for every $n>n_0$.
Call an input $(n,k,x)$ queried once Alice, Bob, or Eve has queried $R(n,k,x)$, and consider the following two events.
\begin{itemize}

\item $\mathrm{Fresh}$: some query $\mathrm{Inv}(n,k,y)$ with $n>n_0$ satisfies $R(n,k,x)\in B(y)$ for an input $(n,k,x)$ not yet queried.

\item $\mathrm{Close}$: for some $n>n_0$, two distinct queried inputs $(n,k,x)$ and $(n,k,x')$ have outputs $R(n,k,x)$ and $R(n,k,x')$ within Hamming distance $20\delta n$.
\end{itemize}
A collision implies $\mathrm{Fresh}$ or $\mathrm{Close}$, because any two outputs in one ball are within distance $20\delta n$.
We consider the modified execution that runs the same protocol and the same Eve, but answers the queries with $n>n_0$ as follows.
\begin{itemize}

\item When $R(n,k,x)$ is queried for the first time, it returns a fresh uniform string in $\bit^{10n}$, and later queries $R(n,k,x)$ return the same string.

\item A query $\mathrm{Inv}(n,k,y)$ returns $x$ if exactly one queried input $(n,k,x)$ satisfies $R(n,k,x)\in B(y)$, and $\bot$ otherwise.
\end{itemize}
The other queries are answered by $\cO$ as in the real execution.
We couple the two executions by taking the fresh string returned by the first query $R(n,k,x)$ to be $R(n,k,x)$.
Under this coupling, the real and modified executions are identical until $\mathrm{Fresh}$ or $\mathrm{Close}$ first occurs.
It therefore suffices to bound the probability of $\mathrm{Fresh}\cup\mathrm{Close}$ in the modified execution.

We first bound the probability of $\mathrm{Fresh}$.
Consider a query $\mathrm{Inv}(n,k,y)$ with $n>n_0$.
The modified execution has not used $R(n,k,x)$ for any input $(n,k,x)$ not yet queried, so each such $R(n,k,x)$ is uniform on $\bit^{10n}$ and independent of the execution so far, hence of $y$.
Thus each such $R(n,k,x)$ lies in $B(y)$ with probability $|B(y)|\cdot2^{-10n}\le2^{10h_2(\delta)n}\cdot2^{-10n}$ by \cref{lem:hamming-ball}.
Since there are at most $2^n$ such inputs for fixed $n$ and $k$, the union bound shows that this query causes $\mathrm{Fresh}$ with probability at most
\begin{align}
2^n\cdot2^{10h_2(\delta)n}\cdot2^{-10n}\le2^{-n/2}\le2^{-\gamma n}\le q^{-120},
\end{align}
where the inequalities use $\delta<1/4$, $\gamma\le1/2$, and $n>n_0$, respectively.
Since the modified execution makes $O(q^{10})$ queries with $n>n_0$ in total, the union bound over these queries shows that $\mathrm{Fresh}$ occurs with probability at most $O(q^{10})\cdot q^{-120}=O(q^{-110})$.

We next bound the probability of $\mathrm{Close}$.
Consider the first query $R(n,k,x)$ with $n>n_0$ at an input $(n,k,x)$.
Its answer is uniform on $\bit^{10n}$ and independent of the execution so far.
Thus the answer lies within Hamming distance $20\delta n$ of each queried output $R(n,k,x')$ with probability at most $2^{10h_2(2\delta)n}\cdot2^{-10n}$ by \cref{lem:hamming-ball}.
Since there are $O(q^{10})$ queried inputs, the union bound shows that this query causes $\mathrm{Close}$ with probability at most
\begin{align}
O(q^{10})\cdot2^{10h_2(2\delta)n}\cdot2^{-10n}\le O(q^{10})\cdot2^{-\gamma n}\le O(q^{10})\cdot q^{-120}=O(q^{-110}),
\end{align}
where the inequalities use $\gamma\le10(1-h_2(2\delta))$ and $n>n_0$, respectively.
The union bound over the $O(q^{10})$ queries with $n>n_0$ shows that $\mathrm{Close}$ occurs with probability at most $O(q^{10})\cdot O(q^{-110})=O(q^{-100})$.

Combining the two bounds, we obtain
\begin{align}
\Pr_{\cO}[\mathrm{Coll}]\le O(q^{-110})+O(q^{-100})=O(q^{-100}),
\end{align}
which concludes the proof.
\end{proof}

Combining \cref{lem:coll} with a bound on the failure of the second condition, which uses that no query is heavy at the end of each learning phase and \cref{lem:approximate-independence}, we bound the probability of $\mathrm{Miss}$.
\begin{lemma}
\label{lem:miss}
$\Pr_{\cO}[\mathrm{Miss}]=O(q^{-4})$.
\end{lemma}
\begin{proof}[Proof of \cref{lem:miss}]
Suppose that $\mathrm{Miss}$ occurs, and consider the first point at which $\mathsf{Good}$ fails.
At this point, either a collision occurs or $\mathrm{dom}_R(\view_A)\cap\mathrm{dom}_R(\view_B)\not\subseteq\mathrm{dom}_R(\view_E)$ starts to hold.
By \cref{lem:coll}, the former case has probability $O(q^{-100})$, and it remains to bound the probability of the latter case.
Since Eve's queries only add inputs to $\mathrm{dom}_R(\view_E)$, the latter case occurs at a step of Alice or Bob.
Before this step, $\mathsf{Good}$ holds and Eve has made fewer than $q^{10}$ queries chosen in step~\ref{item:eve-heavy} of \cref{constr:eve}, so Eve has not aborted.

To bound the probability of the latter case, fix a step of Alice, and suppose that $\mathsf{Good}$ holds and Eve has not aborted before the step.
Let $\mathrm{Hit}$ be the event that Alice's query $Q$ in the step other than a following query to $R$ satisfies $Q=R(n,k,x)$, or $Q=\mathrm{Inv}(n,k,y)$ with $R(n,k,x)\in B(y)$, for some $(n,k,x)\in\mathrm{dom}_R(\view_B)\setminus\mathrm{dom}_R(\view_E)$.
If Alice queries $\mathrm{Inv}(n,k,y)$ in the step and its answer is some $x\ne\bot$, the following query $R(n,k,x)$ satisfies $R(n,k,x)\in B(y)$.
Since $\mathrm{dom}_R(\view_A)\cap\mathrm{dom}_R(\view_B)\subseteq\mathrm{dom}_R(\view_E)$ holds before the step, it fails after the step only if $\mathrm{Hit}$ occurs.

We bound the probability of $\mathrm{Hit}$ by $O(q^{-5})$, conditioned on Eve's view $\view_E$ before the step and on $\mathsf{Good}$.
Under this conditioning, $(\view_A,\view_B)$ follows $\cD^{\view_E}$.
Since Eve has not aborted before the step by our assumption, the preceding learning phase ended, so every possible query $Q$ to $R$ or $\mathrm{Inv}$ with $n>n_0$ satisfies $w(Q)<q^{-6}$.
Hence, by \cref{lem:approximate-independence}, it suffices to show that the probability of $\mathrm{Hit}$ under $\cD^{\view_E}_A\otimes\cD^{\view_E}_B$ is less than $q^{-6}$, since then its probability under $\cD^{\view_E}$ is at most $q^{-6}+O(q^{-5})=O(q^{-5})$.
Fix $\view_A$, which determines Alice's query $Q$.
We can consider only $Q$ with $n>n_0$, since $\mathrm{dom}_R(\view_E)$ contains every input with $n\le n_0$ and hence $\mathrm{Hit}$ does not occur otherwise.
Then whether $\mathrm{Hit}$ occurs is determined by $\view_B$.
Since $\cD^{\view_E}_B$ is the marginal of $\cD^{\view_E}$, the probability of $\mathrm{Hit}$ over $\view_B\gets\cD^{\view_E}_B$ equals its probability over $(\view'_A,\view'_B)\gets\cD^{\view_E}$ with $\view'_B$ in place of $\view_B$.
Since $\mathrm{dom}_R(\view'_B)\setminus\mathrm{dom}_R(\view_E)\subseteq(\mathrm{dom}_R(\view'_A)\cup\mathrm{dom}_R(\view'_B))\setminus\mathrm{dom}_R(\view_E)$, the probability over $(\view'_A,\view'_B)\gets\cD^{\view_E}$ is at most $w(Q)$ by \cref{eq:query-weight}, and hence less than $q^{-6}$.
Averaging over $\view_A\gets\cD^{\view_E}_A$, $\mathrm{Hit}$ has probability less than $q^{-6}$ under $\cD^{\view_E}_A\otimes\cD^{\view_E}_B$.

The same bound holds for every step of Bob.
Averaging over $\view_E$ and summing over all at most $q$ steps, the probability that $\mathrm{dom}_R(\view_A)\cap\mathrm{dom}_R(\view_B)\not\subseteq\mathrm{dom}_R(\view_E)$ starts to hold at a step of Alice or Bob is $O(q^{-4})$.
Combining this bound with \cref{lem:coll}, we obtain
\begin{align}
\Pr_{\cO}[\mathrm{Miss}]\le O(q^{-100})+O(q^{-4})=O(q^{-4}),
\end{align}
which concludes the proof.
\end{proof}

Finally, we bound the probability of $\mathrm{Budget}$, using that each query chosen in step~\ref{item:eve-heavy} of \cref{constr:eve} gives Eve the answer to a query to $R$ of Alice or Bob with probability at least $q^{-6}$.
\begin{lemma}
\label{lem:budget}
$\Pr_{\cO}[\mathrm{Budget}]=O(q^{-3})$.
\end{lemma}
\begin{proof}[Proof of \cref{lem:budget}]
Let $I_s$ indicate that Eve makes her $s$th query chosen in step~\ref{item:eve-heavy} of \cref{constr:eve} while $\mathsf{Good}$ holds.
Since $\mathrm{Budget}$ implies $\sum_sI_s\ge q^{10}$, by Markov's inequality it suffices to bound $\Exp\bigl[\sum_sI_s\bigr]$ from above.

To bound $\Exp\bigl[\sum_sI_s\bigr]$, let $Q$ be Eve's $s$th query chosen in step~\ref{item:eve-heavy} of \cref{constr:eve}, let $\view_E$ be her view immediately before $Q$, and let $X_s$ indicate that one of the following occurs.
\begin{itemize}

\item The query $Q$ causes a collision.

\item Either $Q$ or the following query to $R$ is a query $R(n,k,x)$ with $(n,k,x)\in\bigl(\mathrm{dom}_R(\view_A)\cup\mathrm{dom}_R(\view_B)\bigr)\setminus\mathrm{dom}_R(\view_E)$.
\end{itemize}
Because Alice and Bob together make at most $2q$ queries to $R$ and $\mathsf{Good}$ fails upon the first collision, we always have $\sum_sI_sX_s\le2q+1$.
Hence, it suffices to show that $\Exp[I_sX_s]\ge q^{-6}\,\Exp[I_s]$ for every $s$, since summing over $s$ then gives
\begin{align}
\Exp\Bigl[\sum_sI_s\Bigr]\le q^6\,\Exp\Bigl[\sum_sI_sX_s\Bigr]\le(2q+1)q^6.
\end{align}

To show $\Exp[I_sX_s]\ge q^{-6}\,\Exp[I_s]$, condition on $\view_E$ and on $\mathsf{Good}$.
Under this conditioning, $(\view_A,\view_B)$ follows $\cD^{\view_E}$.
Since Eve chooses $Q$ in step~\ref{item:eve-heavy} of \cref{constr:eve}, $Q$ is heavy at $\view_E$, that is, $w(Q)\ge q^{-6}$.
Thus, by \cref{eq:query-weight}, with probability at least $q^{-6}$, we have $Q=R(n,k,x)$, or $Q=\mathrm{Inv}(n,k,y)$ with $R(n,k,x)\in B(y)$, for some $(n,k,x)\in\bigl(\mathrm{dom}_R(\view_A)\cup\mathrm{dom}_R(\view_B)\bigr)\setminus\mathrm{dom}_R(\view_E)$.
We verify that this implies $X_s=1$ in both cases.
\begin{itemize}

\item If $Q$ is a query to $R$, then $Q=R(n,k,x)$ for such an $(n,k,x)$, so $X_s=1$ immediately.

\item If $Q=\mathrm{Inv}(n,k,y)$, then $Q$ either causes a collision or returns the unique $x$ with $R(n,k,x)\in B(y)$.
In the latter case, Eve's following query $R(n,k,x)$ gives $X_s=1$.
\end{itemize}
Hence, we have $\Pr[X_s=1\mid\view_E,\mathsf{Good}]\ge q^{-6}$.
Since $I_s=1$ exactly when Eve makes her $s$th such query and $\mathsf{Good}$ holds immediately before it, averaging this bound over $\view_E$ gives $\Exp[I_sX_s]\ge q^{-6}\,\Exp[I_s]$.

By Markov's inequality, we obtain
\begin{align}
\Pr_{\cO}[\mathrm{Budget}]\le\Pr_{\cO}\Bigl[\sum_sI_s\ge q^{10}\Bigr]\le
\frac{\Exp\Bigl[\sum_sI_s\Bigr]}{q^{10}}\le
\frac{(2q+1)q^6}{q^{10}}=O(q^{-3}),
\end{align}
which concludes the proof.
\end{proof}

Now we are ready to prove \cref{lem:failure}.

\begin{proof}[Proof of \cref{lem:failure}]
By \cref{lem:failure-decomposition}, the union bound, and \cref{lem:miss,lem:budget}, we obtain
\begin{align}
\Pr_{\cO}[\mathrm{Fail}]\le\Pr_{\cO}[\mathrm{Miss}]+\Pr_{\cO}[\mathrm{Budget}]=O(q^{-4})+O(q^{-3})=O(q^{-3}),
\end{align}
which concludes the proof.
\end{proof}

\subsection{Proof of nonexistence}
\label{subsec:almost-every-oracle}

In this subsection, we prove \cref{thm:no-key-agreement} using the oracle-averaged bound of \cref{thm:learning-attack}.
This bound is on average over the oracle, whereas key agreement relative to a fixed oracle requires correctness only for that oracle.
We therefore transform any protocol so that its correctness error is small relative to every oracle.

\begin{construction}[Self-tested protocol]
\label{constr:self-test}
Let $\Pi$ be a two-party protocol with $(K_A,K_B,\tau)\gets\Pi(1^\secp)$ as in \cref{def:key-agreement}, without assuming its correctness or security.
Let $\Pi'$ be the following protocol, with keys $K'_A,K'_B$ and transcript $\tau'$.
Alice locally simulates both parties of $\Pi$ in $\secp^2$ independent runs, querying the oracle, and checks whether the two keys agree in every run.
If any run disagrees, she sends a failure message and both parties output $0$.
Otherwise, she sends a success message, and the parties run $\Pi$ with fresh coins and output its keys.
\end{construction}

The following lemma shows that $\Pi'$ has a small correctness error relative to every oracle, and that an eavesdropper for $\Pi'$ gives one for $\Pi$.
\begin{lemma}
\label{lem:self-test}
Fix an oracle $\cO$.
Then the following hold.
\begin{itemize}

\item $\Pr[K'_A\ne K'_B]\le\secp^{-2}$.

\item Every eavesdropper $E'$ for $\Pi'$ gives an eavesdropper $E$ for $\Pi$, defined independently of $\cO$, such that
\begin{align}
\Pr[E^{\cO}(1^\secp,\tau)=K_B]\ge\Pr[{E'}^{\cO}(1^\secp,\tau')=K'_B]-\secp^2\Pr[K_A\ne K_B].
\end{align}
\end{itemize}
Here, the primed symbols $K'_A$, $K'_B$, and $\tau'$ refer to ${\Pi'}^{\cO}$, and the unprimed symbols $K_A$, $K_B$, and $\tau$ refer to $\Pi^{\cO}$.
\end{lemma}

\begin{proof}[Proof of \cref{lem:self-test}]
Let $\eta_{\cO}\coloneqq\Pr[K_A\ne K_B]$ for $\Pi^{\cO}$.
For the fixed oracle $\cO$, the $\secp^2$ test runs and the final run are independent.
The keys of ${\Pi'}^{\cO}$ disagree only if all $\secp^2$ test runs agree and the final run disagrees.
Hence,
\begin{align}
\Pr[K'_A\ne K'_B]\le\eta_{\cO}(1-\eta_{\cO})^{\secp^2}\le\frac{1}{\secp^2+1}\le\secp^{-2},
\end{align}
where the second inequality holds because $\eta(1-\eta)^m$ is maximized at $\eta=1/(m+1)$, where it is at most $1/(m+1)$.

Given an eavesdropper $E'$ for $\Pi'$, let $E$ be the eavesdropper for $\Pi$ that prepends a success message to $\tau$ and runs $E'$.
By the union bound, the test in ${\Pi'}^{\cO}$ fails with probability at most $\secp^2\eta_{\cO}$.
Conditioned on the test passing, the rest of ${\Pi'}^{\cO}$ is distributed as an execution of $\Pi^{\cO}$.
Therefore, we obtain
\begin{align}
\Pr\bigl[E^{\cO}(1^\secp,\tau)=K_B\bigr]
&=\Pr\bigl[{E'}^{\cO}(1^\secp,\tau')=K'_B\mid\text{the test passes}\bigr]\notag\\
&\ge\Pr\bigl[{E'}^{\cO}(1^\secp,\tau')=K'_B\land\text{the test passes}\bigr]\notag\\
&\ge\Pr\bigl[{E'}^{\cO}(1^\secp,\tau')=K'_B\bigr]-\secp^2\eta_{\cO},
\end{align}
which concludes the proof.
\end{proof}

\Cref{thm:no-key-agreement} follows by applying \cref{thm:learning-attack} to the self-tested protocol.

\begin{proof}[Proof of \cref{thm:no-key-agreement}]
Suppose, for contradiction, that a two-party protocol $\Pi$ is a key-agreement protocol relative to $\cO$ with positive probability over $\cO$.
Let $\Pi'$ be the protocol obtained from $\Pi$ by \cref{constr:self-test}.
By \cref{lem:normal-form}, we may assume that $\Pi'$ is in normal form with a polynomial $q$.
Since the conditions of \cref{def:normal-form} remain true when $q$ is increased, we can take $q\ge\secp$ so that the error term $O(q^{-3})$ in \cref{thm:learning-attack} is $O(\secp^{-3})$.
Let $E'$ be Eve of \cref{constr:eve} for $\Pi'$.

By the first item of \cref{lem:self-test}, the keys of ${\Pi'}^{\cO}$ agree with probability at least $1-\secp^{-2}$ relative to every oracle $\cO$, so \cref{thm:learning-attack} gives, for all sufficiently large $\secp$,
\begin{align}
\Pr_{\cO}\bigl[{E'}^{\cO}(1^\secp,\tau')\ne K'_B\bigr]\le\secp^{-2}+O(q^{-3})\le2\secp^{-2},
\end{align}
where the second inequality uses $q\ge\secp$.
By Markov's inequality over $\cO$, for all sufficiently large $\secp$,
\begin{align}
\Pr_{\cO}\Bigl[\Pr\bigl[{E'}^{\cO}(1^\secp,\tau')\ne K'_B\bigr]>1/10\Bigr]\le10\Pr_{\cO}\bigl[{E'}^{\cO}(1^\secp,\tau')\ne K'_B\bigr]\le20\secp^{-2},
\end{align}
where the inner probability is for the fixed oracle $\cO$.
Since $\sum_{\secp}20\secp^{-2}<\infty$, the Borel--Cantelli lemma implies that, with probability one over $\cO$,
\begin{align}
\Pr\bigl[{E'}^{\cO}(1^\secp,\tau')=K'_B\bigr]\ge9/10
\label{eq:no-key-agreement:success}
\end{align}
for all sufficiently large $\secp$.

Hence, there is an oracle $\cO$ relative to which $\Pi$ is a secure key-agreement protocol and \cref{eq:no-key-agreement:success} holds for all sufficiently large $\secp$.
By the second item of \cref{lem:self-test} and \cref{prop:efficient-eve}, $E'$ gives a uniform PPT eavesdropper $E$ for $\Pi$ with $\Pr[E^{\cO}(1^\secp,\tau)=K_B]\ge9/10-\secp^2\Pr[K_A\ne K_B]$ for all sufficiently large $\secp$.
Since $\Pi$ is correct relative to $\cO$, $\Pr[K_A\ne K_B]$ is negligible, so
\begin{align}
\Pr\bigl[E^{\cO}(1^\secp,\tau)=K_A\bigr]\ge9/10-\negl(\secp)
\end{align}
for all sufficiently large $\secp$, contradicting the security of $\Pi$ relative to $\cO$.
This concludes the proof.
\end{proof}

\bibliographystyle{alpha}
\bibliography{abbrev3,crypto,reference}

\end{CJK}
\end{document}